\documentclass[pdflatex,sn-nature]{sn-jnl}
\usepackage[T1]{fontenc}
\usepackage{lmodern}
\usepackage{graphicx,amsmath,amssymb,textcomp,xcolor}
\usepackage{booktabs,longtable,array,placeins,etoolbox}
\graphicspath{{./}{figures/}{Figures/}}
\DeclareGraphicsExtensions{.pdf}

\hypersetup{pdftitle={Hierarchical crustal relaxation and seismic hazard after large earthquakes},
 pdfauthor={Davide Zaccagnino, Michele M.C. Carafa and Carlo Doglioni}}
\makeatletter
\patchcmd{\@maketitle}{\vskip21pt}{\vskip-12pt}{}{}
\makeatother

\begin{document}

\title{Hierarchical crustal relaxation and seismic hazard after~large~earthquakes}

\author*[1,2]{\fnm{Davide} \sur{Zaccagnino}}\email{davidezaccagnino@gmail.com}
\author[3]{\fnm{Michele M.C.} \sur{Carafa}}
\author[4]{\fnm{Carlo} \sur{Doglioni}}

\affil[1]{\orgname{Institute of Risk Analysis, Prediction \& Management (Risks-X), Academy for Advanced Interdisciplinary Studies, Southern University of Science and Technology (SUSTech), Shenzhen, China}}
\affil[2]{\orgname{Istituto Nazionale di Geofisica e Vulcanologia (INGV), Roma, Italy}}
\affil[3]{\orgname{Istituto Nazionale di Geofisica e Vulcanologia (INGV), L'Aquila, Italy}}
\affil[4]{\orgname{Department of Earth Sciences, Sapienza University of Rome, Rome, Italy}}

\abstract{After an earthquake, faults and surrounding crustal volumes continue to redistribute stress. Whether this postseismic process is governed by a dominant relaxation timescale or by the progressive activation of interacting structures over a broad range of scales remains debated. To address this question, we analyze postseismic displacement time series from Global Navigation Satellite System (GNSS) stations associated with major earthquakes worldwide, spanning up to three decades, and test exponential, stretched-exponential, and power-law displacements. Models with broad relaxation spectra clearly outperform the exponential model in most cases, including at long times. The power-law and stretched-exponential models often remain difficult to distinguish, although the latter is better theoretically motivated and slightly outperforms the former in longer, higher-quality records. More importantly, we detect a progressive migration of crustal relaxation away from the main fault towards nearby volumes, which suggests hierarchical activation of fault systems. We also derive an empirical scaling law for postseismic displacement as a function of time after the mainshock, its magnitude, and epicentral distance. During the first year, horizontal motion increases approximately sixfold per unit magnitude and decreases nearly inversely with distance. Because postseismic deformation persists well beyond the timescales predicted by exponential models, stress redistribution may continue long after the viscoelastic fault stabilization. Neglecting this long-standing relaxation can bias estimates of tectonic loading for several decades and lead to an underestimation of seismic hazard.}

\maketitle

\section*{Key Points}
\begin{itemize}
	\item Postseismic deformations reveal a broad spectrum of relaxation times consistent with hierarchical fault activation.
	\item Earthquake magnitude and distance govern the amplitude of postseismic deformation more clearly than its temporal decay.
	\item Long-term postseismic deformation can bias geodetic strain rates and increase seismic hazard for decades.
\end{itemize}

\section*{Plain Language Summary}
After an earthquake, fault slip and deformation of the surrounding volumes move stress through the crust. The rate at which the ground slows down can help us understand how this adjustment works. We compare three possible decay laws, using the same slow ground motion measurements recorded at several stations after 21 large earthquakes worldwide. We detect slow relaxation responses involving progressively wider crustal volumes in most records and find a simple empirical law relating how much the crust deforms after an earthquake to the size of the seismic event and the distance from it. These results are important because slow, hidden residual deformation can affect estimates of fault stress loading for several years, producing a bias in the estimated probability of occurrence of a new large event.

\section{Introduction}
When an earthquake occurs, it abruptly changes the stress nearby. 
Afterslip relaxes shear stress on the fault, deviatoric stress relaxes within crustal volumes, and pore-fluid redistribution changes effective stress~\cite{Barbot2010}. 
Global Navigation Satellite System (GNSS) observations record the combined surface expression of these processes with increasing precision~\cite{Montillet2019}. 
Consequently, the temporal decay of postseismic motion can now be observed directly, revealing how quickly the destabilized volumes adjust and whether such stabilization is governed by one dominant timescale or a broad range of values~\cite{Burgmann2008,Sun2014,Agata2019,Pollitz2015}.

Answering this question is important for reasons that go well beyond accurately removing transients from a geodetic time series. Indeed, the patterns of crustal stabilization can reveal the underlying physics controlling this phenomenon; moreover, a persistent deformation can reload neighboring faults, alter the strain field used to infer tectonic rates, and affect seismic hazard~\cite{Pollitz2022viscoelastic}. The response to a stress perturbation can itself vary through the earthquake cycle~\cite{Gallovivc2008, Ader2014response, ZaccagninoStress2021}. 
In the literature, several models and observations connect afterslip with aftershock activity~\cite{Perfettini2004,Helmstetter2009,Itoh2023}; the dominant view is that stress on the fault is transferred to the adjoining volumes via an exponential viscoelastic relaxation~\cite{Freed2001} within months or a few years.  
More recently, thanks to the development of dense, high-quality geodetic networks and longer time series, evidence has been collected for unusually long postseismic transients~\cite{Ingleby2017} which appear better described by laws with thicker tails. More importantly, these \textquotedblleft ghost transients\textquotedblright~seem to affect geodetic strain rates significantly after several decades, as shown by Carafa et~al.~\cite{Carafa2024}; hence, they may be able to impact the recurrence rate of earthquakes and bias seismic hazard assessment in models involving geodetic measurements. Long geodetic time series also provide evidence for possible transient-rheology behaviors suggesting combined-function descriptions~\cite{Dhar2023,Tobita2016, Bonatis2026}.

This evidence highlights the need to test the temporal evolution rigorously. 
So far, a systematic study connecting physical theory, observations and rigorous statistical validation of results on a global scale has been missing. 

Here, we aim at filling the gap in the literature. 

Physically, the question is which dynamics best describe postseismic crustal stabilization: is it a viscoelastic relaxation on a main fault, a hierarchical triggering of slip on multiple faults or a scale-free process involving heterogeneous crustal volumes? 
Mathematically, a power law, an exponential and a stretched exponential look very similar in short or noisy records. However, their eventual behavior differs, especially in the long term, so choosing between them requires more than a visually attractive fit. 
Recent works make these questions increasingly important. 
For instance, the authors of a recent study~\cite{Bonatis2026} use particle filtering to estimate evolving postseismic signals and parameters, testing a stretched exponential alongside exponential, logarithmic and combined responses. Their Tohoku application demonstrates the usefulness of a compact stretched-exponential description, while a combined logarithmic-exponential model provides their best statistical fit. 

Here, we address both the theoretical-physical and the observational questions by investigating whether three fixed temporal families with clear physical meaning can be distinguished using the same available data. We explore temporal intervals of different lengths ranging from early postseismic to long-term crustal stabilization, and test the ability of different models to fit existing observations and predict future ones. 

\section{Three different physical descriptions of relaxation}
After an earthquake, geodetic stations measure a transient displacement over time $t$ 
\begin{equation}
	\boldsymbol u(t)=\boldsymbol A g(t;\theta), 
\end{equation}
where $\boldsymbol A$ represents the amplitude of the signal, and $\theta$ contains temporal parameters.

\subsection{Exponential: a characteristic time drives viscous relaxation}
The exponential displacement usually employed to describe postseismic transients is
\begin{equation}
	u_{\rm exp}(t)=1-e^{-t/\tau},
\end{equation}
so that ground velocity is $v(t)\propto e^{-t/\tau}$. 
Here, $\tau$ is the characteristic time and $v$ is the transient velocity. One dominant mode of a linear viscoelastic system produces this behavior; its Maxwell time (i.e., viscosity divided by the fault shear modulus) provides the timescale, which depends on geometry, mechanical coupling and local lithology. This exponential preference supports a narrow response where the effects of crustal and upper mantle heterogeneity are averaged out. Figure~\ref{fig:physics}A illustrates this first-order description.

\subsection{Power law: crustal heterogeneity activates a multiscale spectrum of relaxations}
For a power-law velocity $v(t)\propto(1+t/c)^{-p}$, the cumulative displacement is
\begin{equation}
	u_{\rm power}(t)=\begin{cases}
		\displaystyle\frac{(1+t/c)^{1-p}-1}{1-p},&p\ne1,\\
		\log(1+t/c),&p=1.
	\end{cases}
\end{equation}
The time $c$ controls the initial curvature and $p>0$ the decay rate. 
Several mechanisms have been proposed to explain such thicker tails. Both rate-dependent frictional afterslip and nonlinear viscous flow can generate extended decay~\cite{Perfettini2004,Helmstetter2009,Agata2019}. 
More generally, a less constrained physical explanation consists in a broad distribution of exponential modes due to the lagged activation of viscous relaxation over a wide range of scales. 
Thus, a cascading activation of a fractal fault network is the most straightforward explanation of a power-law afterslip decay (Figure~\ref{fig:physics}B). 
It is important to notice that, when $p\leq1$, the transient displacement does not reach an asymptotic value, although its velocity vanishes. This feature becomes important when extending the model beyond the observed time series. 

\subsection{Stretched exponential: hierarchical relaxation in fault systems}
\begin{figure}[!htbp]
	\centering\includegraphics[width=\textwidth,height=.73\textheight,keepaspectratio]{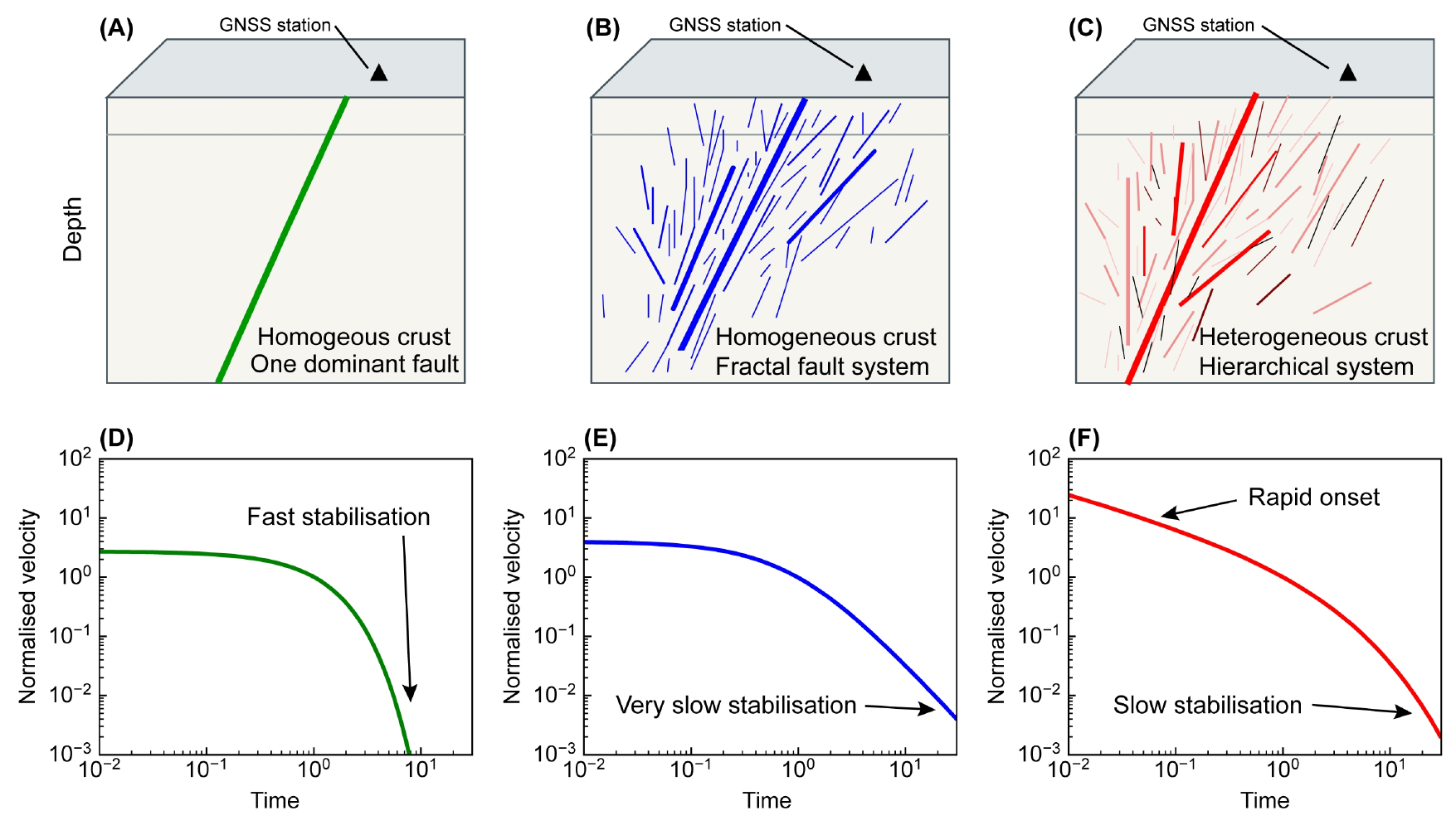}\caption{Three descriptions of crustal stabilization and their physical interpretations. (A,D) A single relaxation mode produces exponential velocity decay. (B,E) A response spanning many spatial scales can produce power-law decay over several timescales. (C,F) Heterogeneous interacting crustal volumes produce a stretched exponential.}\label{fig:physics}
\end{figure}

The stretched-exponential displacement is
\begin{equation}
	u_{\rm stretched}(t)=1-e^{-(t/\tau)^\beta},\quad0<\beta\leq1,
\end{equation}
with associated geodetic velocity $	v(t)\propto t^{\beta-1}e^{-(t/\tau)^\beta}$. 
The exponent $\beta$ provides a measure of how much the temporal evolution departs from an exponential. 
Specifically, for $\beta<1$, the remaining relaxation can be represented by a continuous distribution of exponential modes~\cite{Pollard1946,Johnston2006}. More generally, hierarchical interactions, i.e., interactions in which each element contributes depending on its size and not necessarily proportionally to it, are the standard process producing stretched relaxations~\cite{Palmer1984}. 
In a crustal setting with fault systems composed of segments of many scales, heterogeneous viscosity, stiffness and coupling between weak domains, this model reveals its importance and physical motivation (Figure~\ref{fig:physics}C). 
The stretched-exponential function tends to a finite displacement like the exponential, but its velocity tail decays much more slowly, resembling a power law over a wide range of scales. When $t\ll\tau$, its velocity is approximately $t^{-(1-\beta)}$, so it can be exchanged with a power law with $p\simeq1-\beta$: therefore, resolving the long-term curvature is essential to distinguishing stretched exponentials from power laws, and this requires long, high-quality time series to reveal the tail behavior.

\section{Data and model comparison}
For our investigation, we use Nevada Geodetic Laboratory (NGL) GNSS horizontal time series~\cite{Blewitt2018}. Our analysis requires long, high-quality afterslip recordings following major earthquakes. We select 21 major earthquakes occurring in regions equipped with dense geodetic networks with long-lasting, nearly continuous recordings; the longest monitoring spans almost three decades. 
Stations were chosen on the basis of their proximity to the event among those with the best-resolved postseismic signal. When selecting records on the basis of length and continuity, we skipped recordings with gaps longer than 90 days. Given these quality conditions, normal-faulting sequences are poorly sampled: extracting their postseismic signals requires separating GNSS noise, significant hydrological deformation and overlapping earthquake responses due to generally relatively longer and larger aftershocks with respect to the mainshock; moreover, geometric constraints from rifting would require additional regional analyses to correctly map and analyse GNSS signals, e.g., in the Italian Apennines~\cite{Mandler2021}. Also, due to the larger dip angle of normal faults, these effects are not clearly resolved by our horizontal time-series comparison: this is why we do not include events from rifting regions. 

We fit the time series of horizontal geodetic components $c$ along the north and east directions using the model
\begin{equation}\label{eq:fullobservation}
	\begin{aligned}
		y_c(t)={}&o_c+v_c\frac{t}{Y}
		+\sum_{h=1}^{2}\left[s_{c,h}\sin\left(\frac{2\pi ht}{Y}\right)
		+c_{c,h}\cos\left(\frac{2\pi ht}{Y}\right)\right]\\
		&+\Delta_{c,0}H(t)+\sum_{j=1}^{N_{\rm off}}\Delta_{c,j}H(t-t_j)\\
		&+A_{c,0}\,g_m(t;\theta_0)
		+I_2 A_{c,2}\,g_m(t-t_2;\theta_2)+\epsilon_c(t).
	\end{aligned}
\end{equation}
Time $t$ is measured in days from the mainshock, and $Y$ is one year. The intercept $o_c$ represents the offset, while $v_c$ is the secular velocity in mm/yr. The coefficients $s_{c,h}$ and $c_{c,h}$ describe annual ($h=1$) and semiannual ($h=2$) modulations due to seasonal signals often observed in the data. $H(t)$ is the step function; $\Delta_{c,0}$ is the displacement produced by the mainshock and the $\Delta_{c,j}$ are amplitudes on day $t_j$ related to station failures or sudden reported displacements, all in millimeters. 

For each transient model $m$ at positive $u$ (i.e., after the mainshock), the alternatives for the year-normalised ($Y$) displacement functions are 
\begin{align}
	g_{\rm exp}(u;\tau)&=\frac{1-\exp(-u/\tau)}{1-\exp(-Y/\tau)},\\
	g_{\rm stretched}(u;\tau,\beta)&=\frac{1-\exp[-(u/\tau)^\beta]}{1-\exp[-(Y/\tau)^\beta]},\\
	g_{\rm power}(u;c,p)&=\begin{cases}
		\displaystyle\frac{(1+u/c)^{1-p}-1}{(1+Y/c)^{1-p}-1},&p\ne1,\\[4pt]
		\displaystyle\frac{\log(1+u/c)}{\log(1+Y/c)},&p=1. 
	\end{cases}
\end{align}
Each function is zero for $u\leq0$ (i.e., before the mainshock). 
We include the possibility of a secondary relaxation response, represented by $I_2 A_{c,2}\,g_m(t-t_2;\theta_2)$, when a later earthquake in the same sequence produces a measured horizontal jump exceeding 10\% of the mainshock jump, hence potentially biasing the values of the stabilization curve.
The error $\epsilon_c$ contains the residuals. 
We account for these errors using daily position uncertainties and, for the six-year BIC comparison, an autoregressive correction estimated from pre-event residuals. This technique is able to grasp short-term temporal correlations, but we recognise that GNSS noise can also include longer correlations, such as flicker noise and random walks, that can affect signals over time horizons of up to several years~\cite{LangbeinSvarc2019}. These effects are not fully represented by our corrections and may influence the inferred late-time decay in some cases.

For each station and time window, we compare the three models on the same observations using the Bayesian information criterion, $\mathrm{BIC}= -2\ln(\widehat L)+k\ln n$~\cite{Schwarz1978}. Here, $\widehat L$ represents the maximum Gaussian likelihood of the east and north displacements, which includes the daily uncertainties and correlated errors; $n$ is twice the number of daily positions, and $k$ counts the free parameters of the model. Since all models describe the same observations and share the same error covariance structure, the BIC difference can be written in the simplified form 
\begin{equation}
	\Delta\mathrm{BIC}_{12}= n\ln\left(\frac{Q_1}{Q_2}\right)+(k_1-k_2)\ln n,
\end{equation}
where $Q_i=\mathbf{r}_i^{\mathrm T}\mathbf{C}^{-1} \mathbf{r}_i$ is the weighted sum of squared residuals for model $i$, $\mathbf{r}_i$ is the vector of residuals between observed and modeled east and north displacements, and $\mathbf{C}$ accounts for measurement uncertainties and their correlations. Here, $n$ is twice the number of positions and $k_i$ is the number of free parameters of model $i$. The first term measures the relative goodness
of fit, while the second penalizes model complexity. Negative values support the use of the first model against the second. We identify a preferred model only when all three fits converge and the lowest BIC is more than three units below the second lowest; otherwise, we
consider the comparison unresolved~\cite{Kass1995}.

We compare all 160 station-earthquake records over the first six years after each mainshock (Figure~\ref{fig:comparison} and Table~\ref{tab:allstations}). This common checkpoint allows us to compare the three laws before the number of available records declines. Nevertheless, we still use longer windows to investigate changes in model preference, prediction errors and the persistence of motion where analyses allow it, as documented in figure captions.

The fits are performed using growing records and employing errors provided within the datasets themselves; we additionally test up to one year of subsequent data. Then, we also add further endpoints depending on the total duration of the time series, i.e., quarterly through year two, half-yearly through year six, and yearly thereafter.

\begin{figure}[!htbp]
	\centering\includegraphics[width=\textwidth,height=.73\textheight,keepaspectratio]{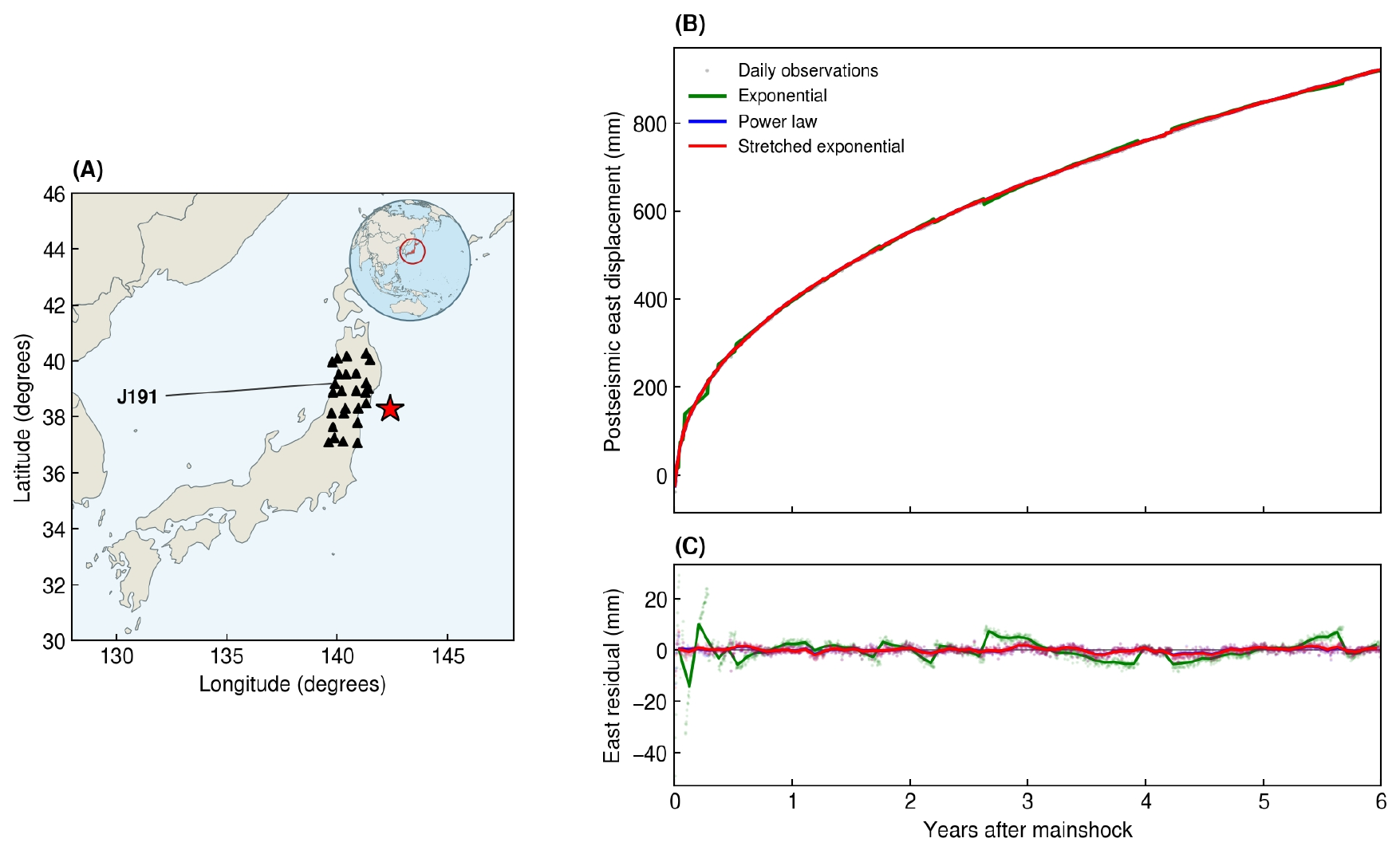}\caption{Tohoku-Oki earthquake ($M_w$ 9.1, 2011) post-seismic stabilization and model fits. (A) Black triangles show the stations employed in the analysis of geodetic time series; the red star marks the epicenter. (B) East component positions at station J191 after detrending the pre-event motion and removing the post-event offset, with three fitted laws. Colors are green for the exponential, blue for the power law and red for the stretched exponential. (C) Observed residuals for each model: light points are the residuals, and solid curves represent their 30-day moving averages.}\label{fig:example}
\end{figure}

Figure~\ref{fig:example} illustrates observations at Tohoku station J191 as an example.

\section{Results}
We compared three postseismic decay laws - exponential, stretched exponential, and power law - by fitting well-resolved geodetic signals from 160 stations which recorded 21 major earthquakes in the last three decades. 

Two results emerge. 
First, broad decay laws outperform a single exponential at most stations. 
Second, distinguishing between the two broad forms is rarely possible with the available record duration, so a fitted decay law is useful mainly when its timescale range is constrained. 

\begin{figure}[!htbp]\centering\includegraphics[width=\textwidth,height=.78\textheight,keepaspectratio]{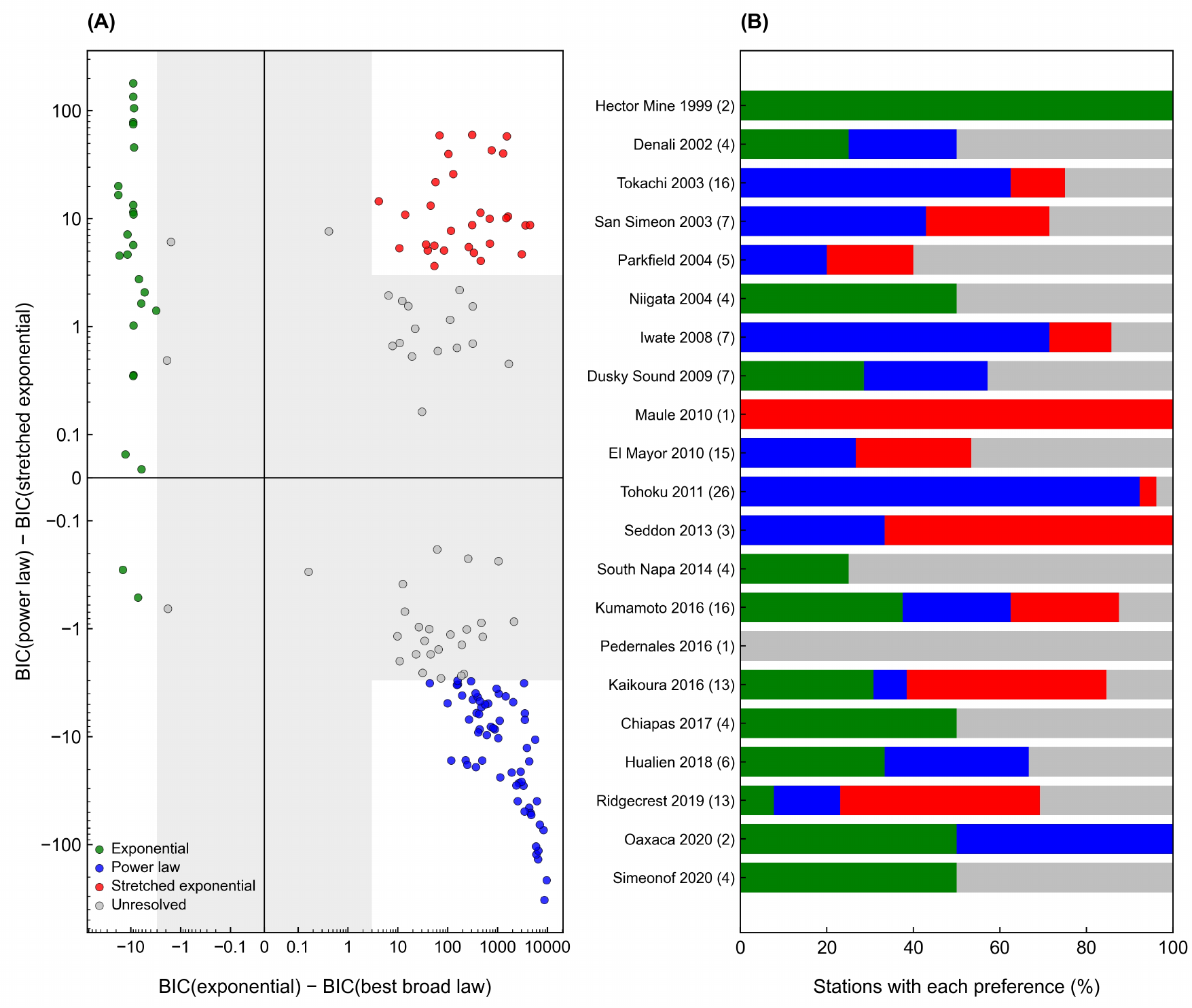}\caption{Performance of the models in GNSS records from 21 earthquakes worldwide over the first six years after each mainshock. (A) BIC difference for each station-event record. Each point represents a station-event time series. Rightward positions favor the better broad law over the exponential; upward positions favor the stretched exponential over the power law. The color of the dots gives the preference; unresolved records are in gray. The shaded bands are $\pm 3$ BIC units wide, representing the non-resolved outputs. (B) Percentage of stations with a preference for each model and percentage with non-resolved outputs. In round brackets is the number of stations available for each event.}\label{fig:comparison}
\end{figure}

Figure~\ref{fig:comparison} summarizes the performance of models. 
Over the first six years, at least one broad law outperforms the exponential by more than three BIC units at 129 stations, but 38 of these remain unresolved between the power law and stretched exponential. At this same endpoint, 61 stations prefer a power law, 30 a stretched exponential, and 26 an exponential, with 43 unresolved. Broad decay is therefore strongly supported at several large-event stations, although it is not universal; in particular, noisy stations tend to favor the exponential.

The resolution of the two broad forms is limited by the timescale range that the records can constrain. Extending the stretched-exponential timescale to $10^7$ days along the computed profiles changes 50 of the 160 decisions, showing that the apparent power-law advantage in the mid-term horizon is not stable. Table~\ref{tab:allstations} reports all station-level BIC differences.

We use the Tohoku earthquake geodetic records, which represent the case with the most available stations for our analysis, to illustrate why fit quality and model separation must be considered together. The smooth postseismic trajectory there is reproduced closely by both broad laws, and residuals remain distinguishable over thousands of daily measurements. A BIC preference is therefore a relative statement; systematic residuals can reveal that all three descriptions remain acceptable or, conversely, incomplete given the chosen level of resolution.

\begin{figure}[!htbp]\centering\includegraphics[width=\textwidth,height=.74\textheight,keepaspectratio]{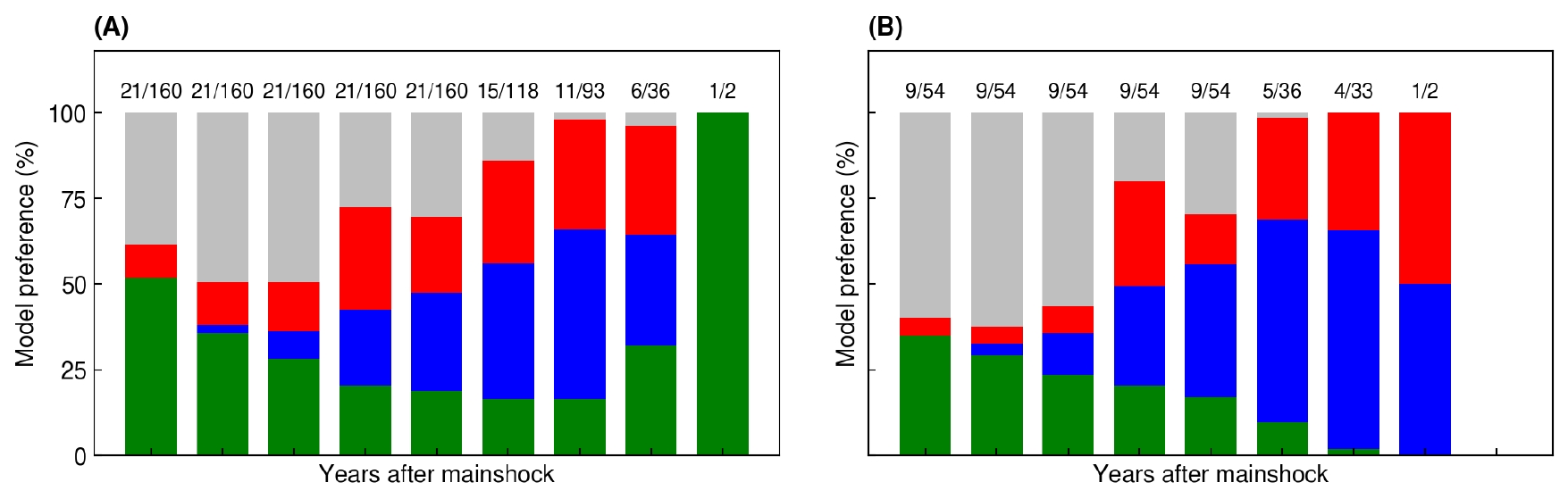}\caption{Observed model preferences by earthquake age and station noise. (A) All records; (B) highest recording quality (noise scatter smaller than 1.5 mm before the mainshock). Green, blue and red correspond to a BIC lead greater than three for the exponential, power law and stretched exponential, respectively; grey is unresolved. The numbers above the bars represent the number of earthquake/station records available.}\label{fig:quality}
\end{figure}

\begin{figure}[!htbp]\centering\includegraphics[width=\textwidth,height=.76\textheight,keepaspectratio]{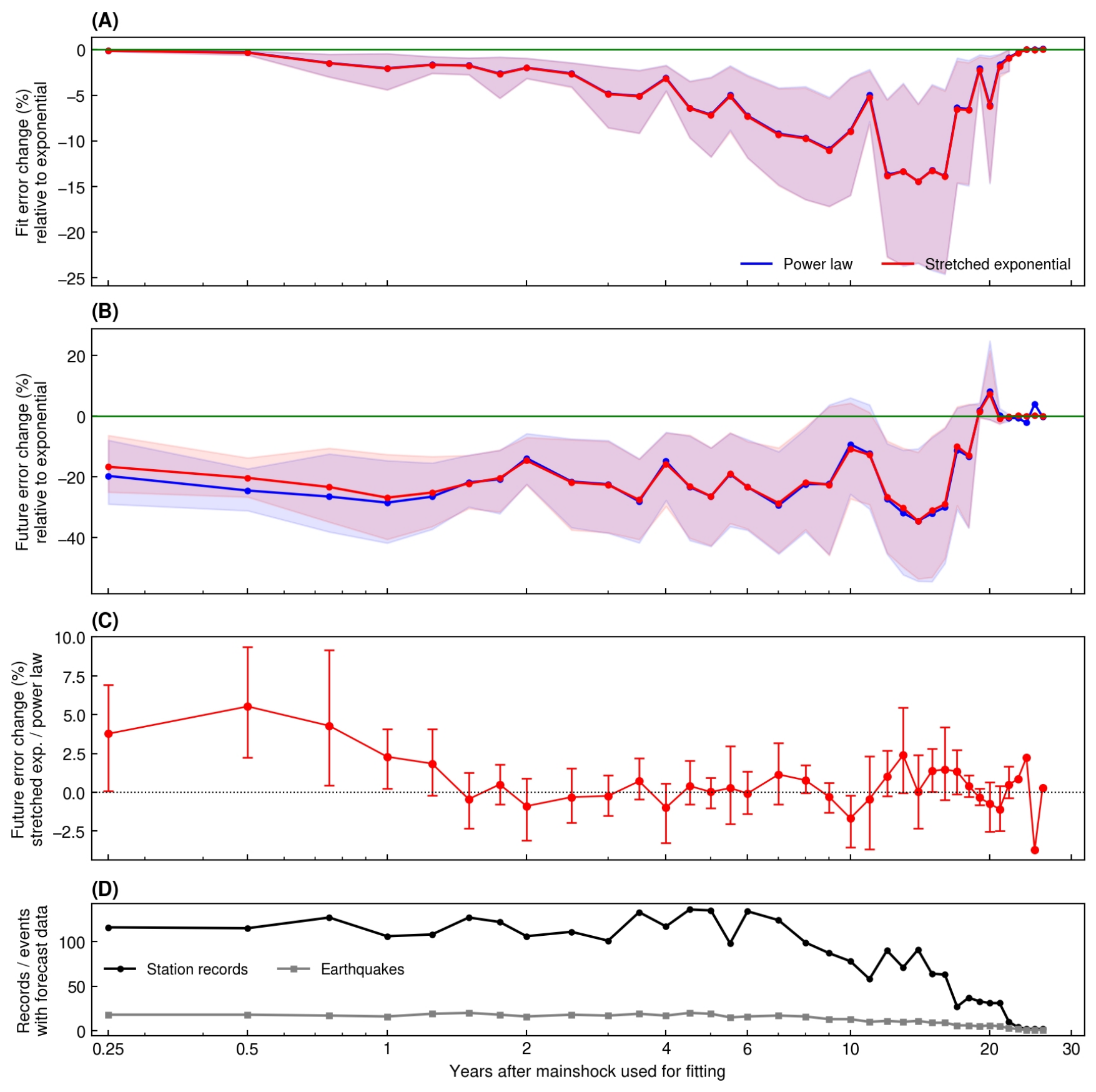}\caption{Performance of post-seismic relaxation models over time. (A) Fitted RMSE relative to the exponential. (B) RMSE of the next-year predicted trajectory with respect to the observed path relative to the exponential. (C) Subsequent stretched-exponential error relative to the power law. Negative percentages indicate smaller error. (D) Available station records with at least 90 successive daily observations for prediction, and the number of earthquakes investigated. Stations are averaged among the earthquakes with uniform weights. Shadows and bars represent 95\% confidence intervals obtained by drawing 1000 bootstrap samples of earthquakes (A) and adding 90-day predictions (B, C).}\label{fig:forecast}
\end{figure}

For this reason, we investigate whether broad laws also predict future observations better than exponentials. 
Forecast tests confirm this at early and intermediate times. The predictive error relative to the exponential is about 0.72 for the stretched exponential and power law at one year; this value increases to 0.77 for both at six years. 
After 20 years, the ratio is larger than 1.0 for the power law and slightly smaller for the stretched exponential (in this case, the test only employs the 6 earthquakes and 31 stations with the necessary record length). In both cases, the ratio is still compatible with unity because of the smaller number of long records and the weak constraints on late-timescale behavior. Figure~\ref{fig:forecast} separates error within the fitted interval from error against subsequent observations: in both cases, the broad models clearly outperform the exponential. 
It is interesting to notice that station noise (in terms of scatter amplitudes) does not control these preferences. Figure~\ref{fig:quality} shows that success rates are similar for different noise classes: after six years, a broad law is preferred in about 54\% of low-noise stations, 58\% of intermediate-noise stations, and 55\% of high-noise stations, although the effect is stronger in longer recordings. Indeed, an early exponential preference can arise simply because a shorter record does not resolve the features of curvature, while high noise levels can make fits and predictions unstable in the long term. 
We did not test sensitivity to different forms of noise~\cite{LangbeinSvarc2019}, but this result is a first-order output for the robustness of our results. 


\begin{figure}[!htbp]\centering\includegraphics[width=\textwidth,height=.73\textheight,keepaspectratio]{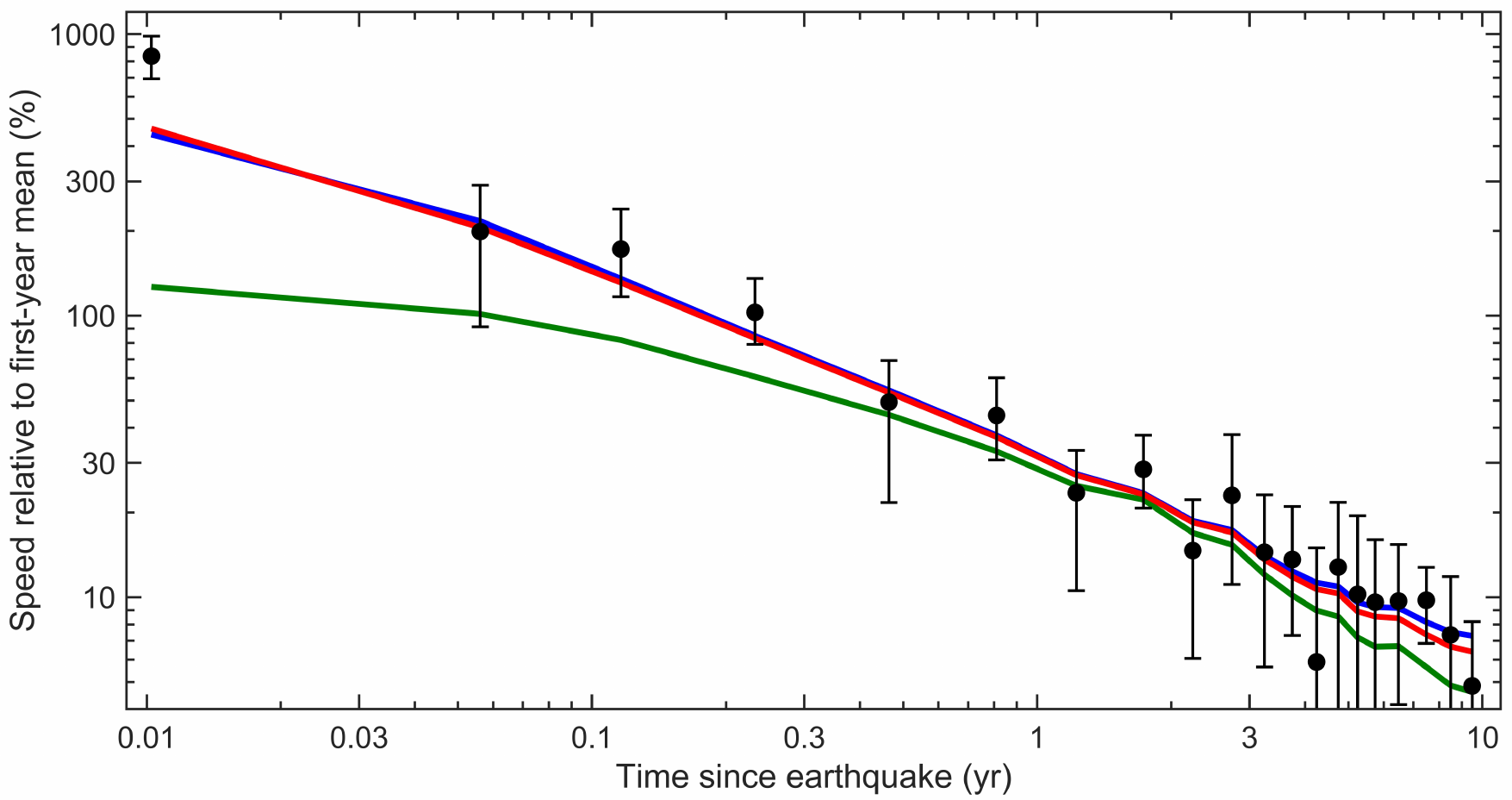}
\caption{Mean postseismic velocity at GNSS stations through 10 years after mainshocks in a log-log plot. Error bars represent 95\% confidence intervals. Green, blue and red curves denote the exponential, power-law and stretched-exponential model predictions over all the stations at that elapsed time, respectively. Velocities are projected onto each station's first-year direction and normalised by its original first-year mean speed. Stations are averaged within earthquakes to avoid sampling bias. The final interval (9-10 years) contains 78 station records from 12 earthquakes.}\label{fig:velocity_stack}
\end{figure}

As a next step, we want to quantify the persistence of the signal over time. 
Figure~\ref{fig:velocity_stack} follows 120 records from 17 earthquakes with a well-resolved first-year direction and no included secondary response due to major aftershocks. We estimate GNSS velocities from segments of the horizontal displacement time series. We project each velocity onto the first-year direction and divide by the first-year mean speed. Between years 9 and 10, the 78 remaining records from 12 earthquakes give a mean of about 4.8\% of the first-year speed with a 95\% interval of 0.3-8.2\%. All three model averages fall within this interval. 

We next want to better understand what drives the long-term persistence of the postseismic signal: a slow relaxation on the main fault or a hierarchical activation of faults nearby? 

\begin{figure}[!htbp]
\centering
\includegraphics[width=\textwidth]{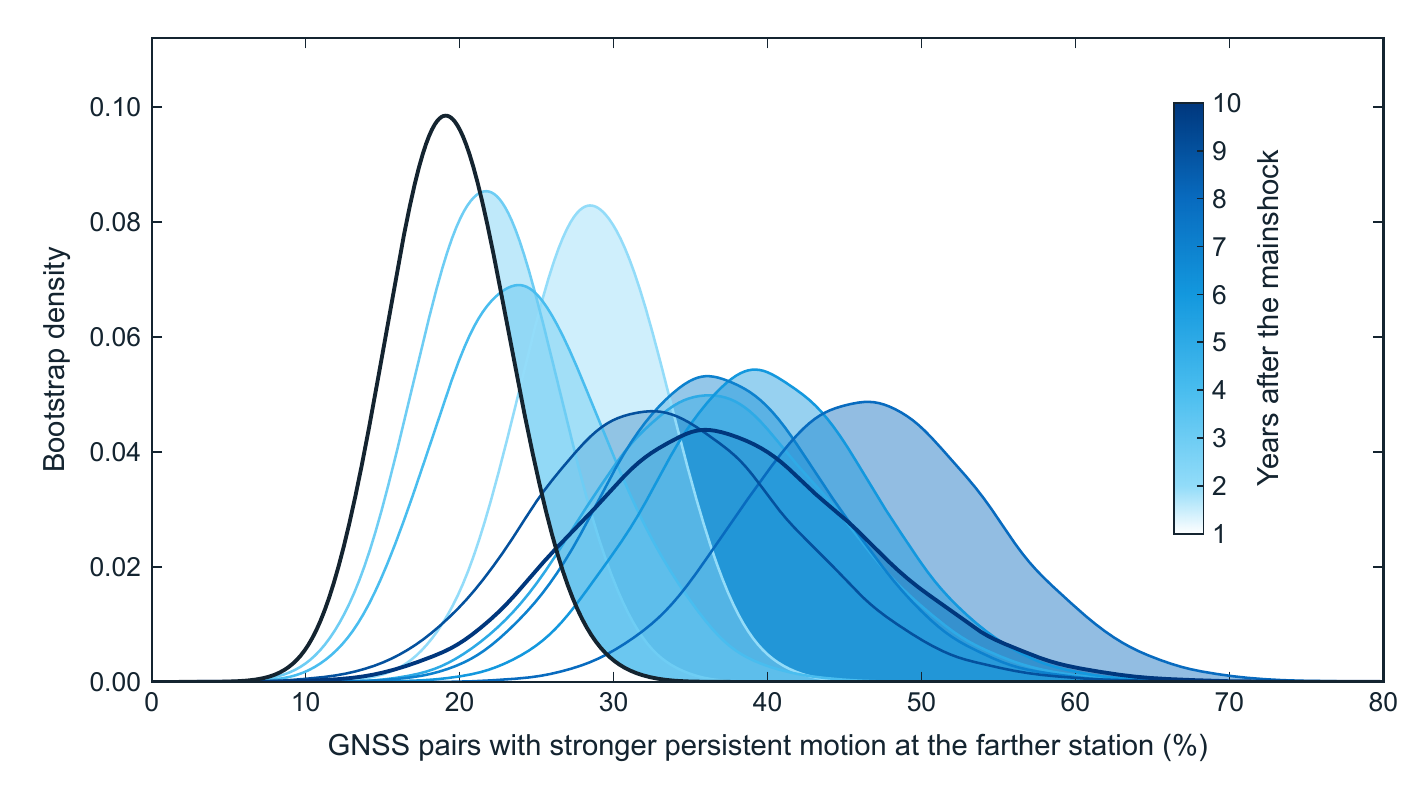}
\caption{Spatial drift of the persistence of postseismic motion at GNSS stations. Each curve shows the bootstrap distribution of the percentage of pairs in which the farther station has the larger velocity along its 1-year postseismic relaxation direction. The color scale runs from white (year~1) to dark blue (year~10). Using all available pairs, the mean rises from 19\% in year~1 (17 earthquakes) to 38\% in year~10 (ten earthquakes), suggesting a progressive hierarchical relaxation involving crustal volumes adjoining the main faults.}
\label{fig:distance_persistence}
\end{figure}

To do this, we compare all pairs of GNSS stations available for each earthquake over time (Figure~\ref{fig:distance_persistence}). Then, we calculate how often the station farther from the epicentre in each pair has the larger velocity along its first-year direction (the marker of postseismic relaxation). Afterwards, we average the percentages, assigning the same weight to each earthquake.
The nearer station usually moves faster, but this pattern weakens with time. Comparing the same pairs in each later year and in year~1, we find that the farther station has the larger projected velocity in 20\% of comparisons in year~1, 33\% in years~2-10 and 40\% in years~6-10. 

\begin{figure}[!htbp]
	\centering
	\includegraphics[width=\textwidth]{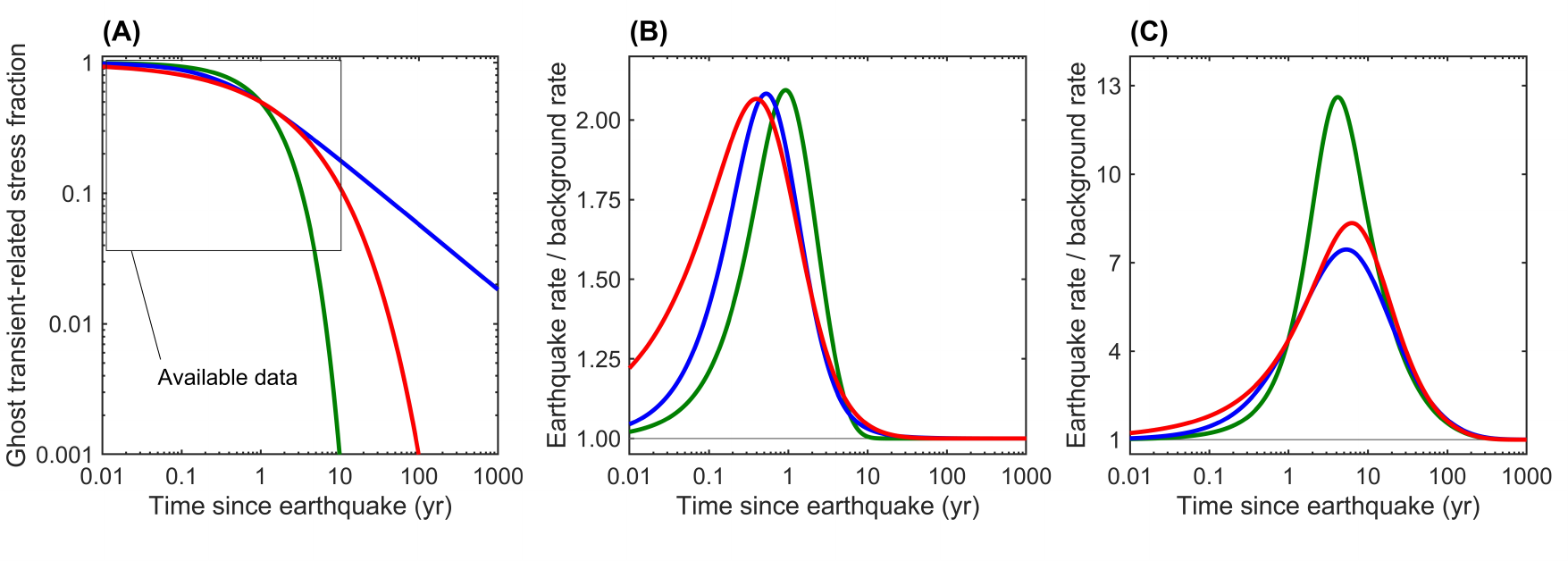}
	\caption{Theoretical seismic response to three postseismic relaxation models. (A) Fraction of the total stress still to be transferred to the receiver faults. All three curves transfer the same total stress, half of it in the first year; no instantaneous coseismic stress step is imposed. Green denotes the exponential, blue the power law ($p=1.5$), and red the stretched exponential ($\beta=0.5$). (B,C) Earthquake rate relative to the background rate for adjustment times of 1 and 100 years, respectively.}
	\label{fig:discussion_dynamic_hazard}
\end{figure}

The numerical simulations illustrate how long stress transfer could continue beyond the geodetic record. Figure~\ref{fig:discussion_dynamic_hazard}A shows the fraction of the imposed postseismic stress that remains to be transferred.

However, although the persistence of ghost geodetic transients is strong, the available data do not allow reliable long-term resolution even in the presence of good or excellent fits due to noise and the still poorly resolved tail behavior. 

\section{Discussion}
\subsection{Stress redistribution and crustal memory}
Our results have implications for the mechanics of postseismic crustal stabilization. 
Where stretched-exponential and power-law decay outperform exponentials, one characteristic relaxation time is insufficient to describe the observations. A physical interpretation is that earthquake-induced stress redistribution mobilises a hierarchy of small and large fault patches with detectable anelastic properties, whose different strengths and relaxation times sustain deformation over a large crustal volume~\cite{ross2017abundant, bryan2025crustal, raimbault2025weak} potentially also beyond the relocking of the main fault~\cite{Tomita2026}. A mechanical basis for supporting this hierarchical view is that the stress required for earthquake nucleation can depend on the size of a fault patch~\cite{ohnaka1999scaling, ohnaka2004constitutive, ZaccagninoNucleation2026}. Their overlapping responses can produce broad decay, with progressively slower processes contributing to the late motion. 
Therefore, observations and theory support the hypothesis that post-seismic stabilization tends to be distributed within crustal volumes (in agreement with previous literature highlighting the role of adjoining crustal volumes in driving post-mainshock activity, e.g.,~\cite{piombo2005post, pollitz2008effect, ryder2014geodetic, nevitt2017impacts, wimpenny2017fault, aslam2018effect, gualandi2020post, antoine2022off, aben2023rupture, sardeli2024spatiotemporal, Tomita2026}), not only on major faults, although the temporal fits alone still cannot separate their contributions. Joint temporal and spatial analyses are indeed needed to distinguish post-mainshock dynamics from other rheology-driven deformations~\cite{Marsman2025,Loveless2025}. 
For instance, the geodetic inversions after the Noto earthquake require both afterslip and viscous relaxation, with the balance deemed to depend on vertical observations and rheology~\cite{Suito2025,Kim2026}, or, alternatively, slip on a parallel fault and deformation in a weak zone~\cite{Ma2025}. At Samos, combined GNSS and InSAR observations provide an independent spatial constraint on postseismic deformation~\cite{BonatisSamos2026}.

Nevertheless, the link between decay shape and rheology is not unique. For instance, Viesca and Dublanchet~\cite{ViescaDublanchet2019} show that a fault with resistance proportional to slip velocity, coupled elastically to the surrounding rocks, can produce a slip rate proportional to $1/t$ and logarithmic displacement. Therefore, spatial stress transfer can generate broad decay even with a linear viscous fault law, potentially without requiring a cascade on a fractal fault network. Locked fault boundaries may eventually restore exponential decay, making geometry as relevant as the local constitutive law. A further distinction is between fault re-locking and the end of regional relaxation. Recently it has been shown that seafloor and onshore observations after Tohoku indicate the recovery, within about a decade, of a megathrust locking pattern similar to that before 2011, while crustal/upper-mantle relaxation still continues~\cite{Tomita2026}. These results support the idea that surface transients can persist in surrounding volumes long after afterslip on the relocked fault has ceased.

To better understand whether main faults or crustal volumes with secondary faults drive the postseismic stabilization in the long term, we realize some specific analyses. 
The first interesting result is that, over time, epicentral distance becomes a poorer predictor of postseismic velocity (Figure~\ref{fig:distance_persistence}). If all stations followed the same decay law and differed only in amplitude, the station with the larger initial velocity would always move faster in the absence of noise. This result would be compatible with a relaxation process mostly occurring on the main fault. Conversely, as slip near the main rupture slows down, stress redistribution could activate secondary faults, increasing the contribution of the surrounding crust to the observed motion: this scenario is compatible with a hierarchical relaxation of the whole crustal volume involving both the main and smaller faults. 
When we divided each velocity by the station's first-year speed, the farther station showed stronger relative persistence in 55.0\% of pairs. Most importantly, Figure~\ref{fig:distance_persistence} shows that as time passes after the mainshock, an increasing part of the postseismic deformation is produced in more distant crustal volumes, suggesting the progressive involvement of nearby faults. 

Beyond its physical implication, the persistence of postseismic relaxation processes over longer timescales than previously thought challenges the comfortable assumption of constant long-term GNSS strain rates. 
Our results suggest that spatial gradients in GNSS velocities can partially be due to slowly evolving earthquake-cycle contributions, rather than representing a stationary tectonic background, consistent with recent research~\cite{martin2022have, iaffaldano2025apulia}. These ``ghost transients'' are modulations produced by the cycle-average motion: their influence can persist for decades and, depending on rheology and past earthquake occurrences, even for a few centuries~\cite{Hearn2013,Carafa2024}. 
Removing only a short exponential transient may therefore incorrectly associate residual deformation with the secular strain rate~\cite{Carafa2024}, biasing estimates of fault stress loading. Accounting for these long-lasting contributions requires reconstructing the timing and magnitude of past earthquakes, including those predating instrumental observations, for which paleoseismological evidence provides valuable constraints~\cite{DiNaccio2026}.

This perspective highlights how faults and their surrounding volumes cannot be considered separate mechanical systems: the surrounding rock volumes store strain energy, faults focus rapid coseismic slip, and their mechanical coupling and rheology modulate the redistribution of stress over time~\cite{ViescaDublanchet2019,Tomita2026}.
Broad relaxation processes suggest the occurrence of delayed stress transfer, while the evidence of fault weakness and structural heterogeneity influences how deformation is partitioned~\cite{Zaccagnino2025}, resulting in complex patterns of stress accumulation and release. The presence of anelastic zones adjoining major faults contributes to initially accommodating part of the imposed deformation and progressively transferring stress toward other seismic sources~\cite{Zaccagnino2026}.

Continuous stress modulations can indeed affect delayed triggering, as shown in studies of the Landers-Hector Mine sequence, Iquique, and Anchorage~\cite{Freed2001,Itoh2023,Segou2020}. However, seismicity does not simply mirror GNSS velocity decay: translating a loading history into earthquake occurrence also depends on the stress state of the receiver fault and on its geometry~\cite{Dieterich1994,Helmstetter2009,ChurchillAftershocks2022}. 
Moreover, global analyses show wide variability in afterslip and no simple proportionality between relative afterslip moment and damaging-aftershock productivity~\cite{Churchill2022,ChurchillAftershocks2022}. Interpreting a rate increase therefore requires independent evidence about its source: foreshock patterns have been investigated and found to correlate with the area they involve~\cite{ZaccagninoDoglioni2026}.

However, the key point is that crustal memory resides not only on the main faults, but in the co-evolving surrounding volumes as well, allowing past earthquakes to modulate subsequent loading long after their rapid postseismic slip stabilization has subsided~\cite{Barani2025}. 

\subsection{Postseismic loading and delayed seismicity}
\label{sec:discussion_ghost_hazard}
Crustal relaxation can load nearby faults long after the most evident surface motion has vanished, producing ghost transients that may be mistaken for steady tectonic deformation~\cite{Hearn2013,Pollard1946,Johnston2006}. 

Now we compare how the three models affect the earthquake rate on a fault network. 
Let $R_0$ be the normal rate of seismic events above a given magnitude, $\dot C_{\rm tect}$ the tectonic stress rate, and $\dot C_{\rm post}(t)$ the additional post-seismic stressing rate. 
With $f(t)=\dot C_{\rm post}(t)/\dot C_{\rm tect}$, the earthquake rate $R(t)$ approaches the following value when the total stressing rate is positive and changes slowly: 
\begin{equation}
	R(t)\simeq R_0[1+f(t)].
	\label{eq:discussion_simple_rate}
\end{equation}
Given a certain temporal evolution of the strain rate, the Poisson probability of at least one ($N\geq 1$) earthquake above that magnitude during an interval of duration $T$ is
\begin{equation}
	P_r(N\geq1;[t,t+T])=
	1-\exp\!\left[-\int_t^{t+T}R(s)\,ds\right].
	\label{eq:discussion_rate_state}
\end{equation}
During early afterslip, loading can change rapidly before seismicity has re-balanced stress within the system. In this case, a time-dependent seismicity model based on Dieterich~\cite{Dieterich1994} and Heimisson and Segall~\cite{HeimissonSegall2018} must be implemented. 
At constant effective normal stress $\sigma_{\rm eff}$, the friction parameter $a$ defines a stress scale $a\sigma_{\rm eff}$. The time required for tectonic loading to add this stress is
\begin{equation}
    t_a=\frac{a\sigma_{\rm eff}}{\dot C_{\rm tect}}.
\end{equation}
If we write $q(t)=R(t)/R_0$ for the seismic rate relative to the background rate, the model gives
\begin{equation}
    \frac{dq}{dt}=\frac{q}{t_a}\,[1+f(t)-q].
    \label{eq:discussion_dynamic_rate}
\end{equation}
Then, $q$ rises when it is below $1+f$ and falls when it is above it. 
We employ this model to calculate the effect of rapid stress transfer on mid-term seismic activity as a consequence of afterslip. See Figure~\ref{fig:discussion_dynamic_hazard}B,C. 
In general, the number of events expected to occur as a consequence of postseismic relaxation is 
\begin{equation}
	N_{\rm exc}(T) = \int_0^T [R(t)-R_0]\,dt
	\label{eq:discussion_excess_count}
\end{equation}
This number depends on both the history of the process and the time required for the receiver faults to respond.
This distinction is important in intraplate or volcanic regions, where slow tectonic loading can give a long adjustment time while the stress provided by magma chamber instability and earthquake clustering may have amplitudes orders of magnitude larger than the background~\cite{SteinLiu2009, ZaccagninoSantorini2025}. For New Madrid, historical earthquake rates support ongoing background activity~\cite{PageHough2014}, while spatial clustering also suggests a contribution from long-lived aftershocks~\cite{ChenLiu2023}.
The general implication, however, is that exponential, stretched-exponential, and power-law loading produce different earthquake rates because their stress transfer follows a different temporal evolution. Therefore, it is key to employ the most supported model for applications to geodetic time series forecasting and seismic hazard. 

\subsection{An empirical distance-magnitude-time geodetic post-seismic law}
\label{sec:discussion_magnitude_distance}
\begin{figure}[!htbp]
	\centering
	\includegraphics[width=\textwidth]{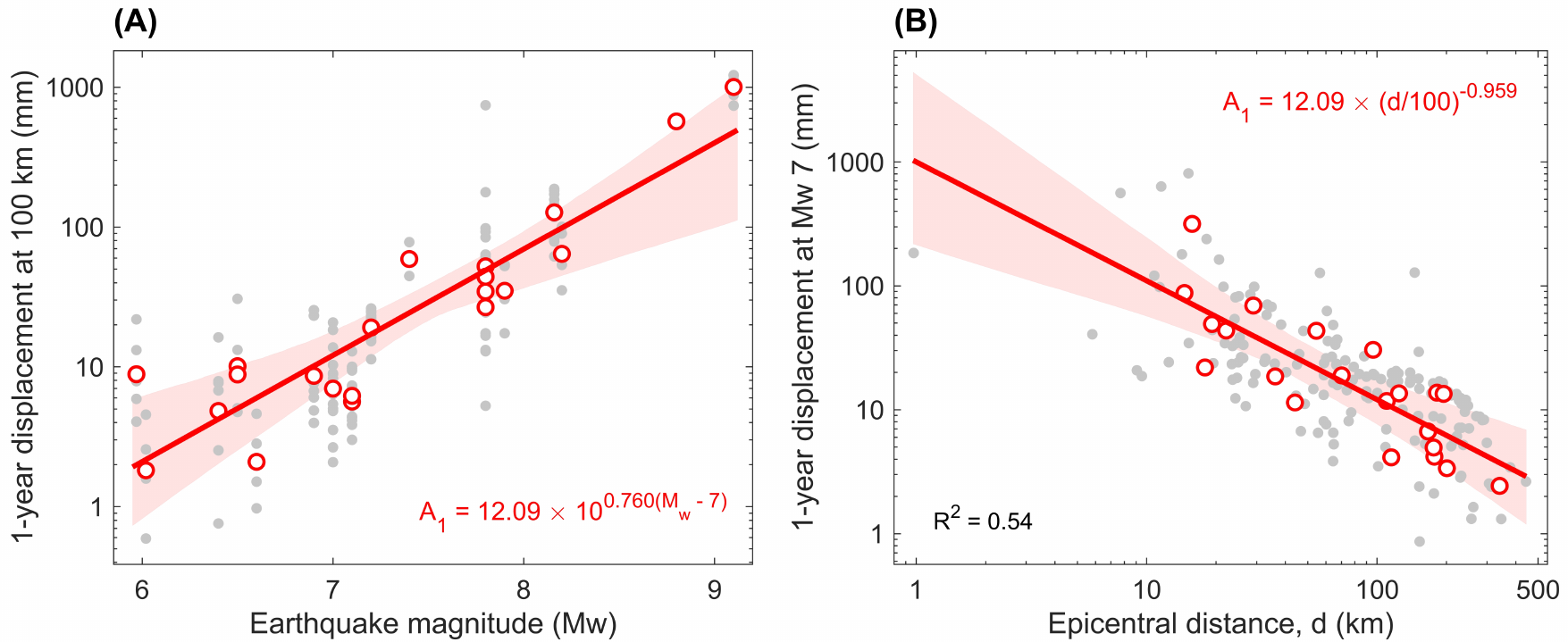}
	\caption{Amplitude of the post-seismic displacement 1 year after the mainshock as a function of its magnitude and station distance for the stretched-exponential model. Grey points represent the 160 station amplitudes; red circles show the geometric averages for each of the 21 earthquakes. (A) Amplitudes adjusted to 100~km using the fitted distance coefficient, plotted against magnitude. (B) Amplitudes adjusted to $M_w=7$ using the fitted magnitude coefficient, plotted against epicentral distance. The red line is the best-fitting relation and shading represents the 95\% confidence intervals.}
	\label{fig:discussion_se_scaling}
\end{figure}

Our search for a suitable law to fit, forecast and understand the physical processes involved in afterslip and crustal post-seismic stabilization resulted in clear evidence for broad relaxation dynamics, although the most appropriate model is still poorly constrained. 
While the temporal parameters remain poorly constrained, the one-year displacement amplitude shows a systematic dependence on magnitude and epicentral distance (Figure~\ref{fig:discussion_se_scaling}A,B). 
Given the magnitude of the mainshock, can we predict the amplitude of displacement produced by the afterslip at a given distance?
Using all 160 station records from the 21 selected earthquakes and attributing equal weight to each seismic event (not to recordings, to avoid sampling bias), we get the following empirical distance-magnitude-time afterslip cumulative amplitude law for the stretched exponential  
\begin{equation}
	\widehat u_{\rm stretched}(t; d, M_w) \approx
	12 \times 10^{0.76(M_w-7)}
	\left(\frac{d}{100}\right)^{-0.95}\frac{1-\exp[-(t/\tau)^\beta]}{1-\exp[-(1\,\mathrm{yr}/\tau)^\beta]}. 
		\label{eq:discussion_se_amplitude}
	\end{equation}
	Here, $d$ is epicentral distance in kilometers, $t$ is time after the earthquake, and $u$ is horizontal displacement excluding the coseismic jump in millimeters. The fraction equals one after 1 year, so the expression before the fraction represents the 1-year afterslip amplitude at distance $d$ after a magnitude $M_w$ earthquake. 
	The temporal parameters $\tau$ and $\beta$ must still be estimated from a time series; however, the law above can be used straightforwardly to estimate the amplitude of the afterslip after one year by setting the fraction equal to 1.
	This formula can be used for predicting the afterslip amplitudes after large earthquakes ($M_w \geq$ 5.5-6.0) at distances larger than the characteristic rupture size of the mainshock's seismic source. Indeed, near large ruptures, epicentral distance is only a rough measure of source proximity; moreover, station azimuth, fault orientation, and rheology cannot be neglected and explain the dominant contributions to the observed afterslip amplitudes~\cite{Churchill2022}. 

\FloatBarrier
\section{Conclusions}
Evidence shows that postseismic geodetic transients are generally broader and more persistent than an exponential visco-elastic relaxation. Power-law and stretched-exponential trends outperform the exponential at several stations after major seismic events worldwide. Distinguishing between the two forms is still challenging due to limited datasets and noise in the data. 
Conversely, the spatial-magnitude scaling is much better constrained, returning empirical 1-year amplitude laws $u \propto 10^{0.76(M_w-7)}$ and $u \propto d^{-0.95}$ that can be used, if far enough from the seismic source, for forecasting future geodetic displacements. 
The occurrence of longer-than-expected postseismic transients can bias tectonic rate estimates and sustain elevated seismic rates long after stress loading has weakened even for several decades. Therefore, accurate modeling of postseismic stress transfer inferred from geodetic strain rates is crucial to accurately assess mid-term seismic hazard.

\section*{Acknowledgments and Open Research}
Geodetic time series data are available on the website of the Nevada Geodetic Laboratory~\cite{Blewitt2018}. 
Matlab scripts are available upon reasonable request to Davide Zaccagnino. 
The authors used DeepSeek to assist with improving the fluency of the manuscript and visualization and to perform code debugging. The authors take full responsibility for the analyses, their interpretation and the final content of the manuscript.

\FloatBarrier
\bibliography{ref}

\clearpage
\section*{SUPPORTING INFORMATION}
\setcounter{figure}{0}
\renewcommand{\thefigure}{S\arabic{figure}}
\renewcommand{\theHfigure}{supp.\arabic{figure}}
This supplementary information contains 
\begin{itemize}
	\item 3 tables reporting the selected stations, the analysed postseismic transients and the models' performance;
	\item 1 supplementary figure reporting the stability of power-law exponents in selected time series; 
	\item 22 figures with full results of the spatial-temporal analyses for 21 post-seismic relaxations at 160 stations and an additional case (Noto earthquake, 2025);
	\item One figure with the distance-magnitude scaling fitted using a power-law model. 
\end{itemize}

\begingroup
\small
\setlength{\tabcolsep}{3pt}
\renewcommand{\arraystretch}{1.80}
\setlength{\LTcapwidth}{\linewidth}
\begin{longtable}{@{\extracolsep{\fill}}llcrrrr@{}}
	\caption{Earthquakes and GNSS stations used in our analysis. Dates (UTC), moment magnitudes ($M_\mathrm{w}$) and epicentral coordinates follow the USGS earthquake catalog. Latitudes are positive northwards and longitudes positive eastwards. $N$ denotes the number of stations analysed for each earthquake.}\label{tab:regions}\\
	\toprule
	Earthquake & Country & Date & $M_\mathrm{w}$ & Lat.\ ($^\circ$) & Lon.\ ($^\circ$) & N\\
	\midrule
	\endfirsthead
	\toprule
	Earthquake & Country & Date & $M_\mathrm{w}$ & Lat.\ ($^\circ$) & Lon.\ ($^\circ$) & N\\
	\midrule
	\endhead
	\bottomrule
	\endfoot
	Hector Mine & California & 1999-10-16 & 7.1 & $34.60$ & $-116.27$ & 2\\
	Denali & Alaska & 2002-11-03 & 7.9 & $63.51$ & $-147.45$ & 4\\
	Tokachi & Japan & 2003-09-25 & 8.2 & $41.82$ & $143.91$ & 16\\
	San Simeon & California & 2003-12-22 & 6.5 & $35.70$ & $-121.10$ & 7\\
	Parkfield & California & 2004-09-28 & 6.0 & $35.82$ & $-120.37$ & 5\\
	Niigata & Japan & 2004-10-23 & 6.6 & $37.23$ & $138.78$ & 4\\
	Iwate & Japan & 2008-06-13 & 6.9 & $39.03$ & $140.88$ & 7\\
	Dusky Sound & New Zealand & 2009-07-15 & 7.8 & $-45.76$ & $166.56$ & 7\\
	Maule & Chile & 2010-02-27 & 8.8 & $-36.12$ & $-72.90$ & 1\\
	El Mayor & Mexico & 2010-04-04 & 7.2 & $32.29$ & $-115.30$ & 15\\
	Tohoku & Japan & 2011-03-11 & 9.1 & $38.30$ & $142.37$ & 26\\
	Seddon & New Zealand & 2013-07-21 & 6.5 & $-41.70$ & $174.34$ & 3\\
	South Napa & California & 2014-08-24 & 6.0 & $38.22$ & $-122.31$ & 4\\
	Kumamoto & Japan & 2016-04-15 & 7.0 & $32.79$ & $130.75$ & 16\\
	Pedernales & Ecuador & 2016-04-16 & 7.8 & $0.38$ & $-79.92$ & 1\\
	Kaikoura & New Zealand & 2016-11-13 & 7.8 & $-42.74$ & $173.05$ & 13\\
	Chiapas & Mexico & 2017-09-08 & 8.2 & $15.02$ & $-93.90$ & 4\\
	Hualien & Taiwan & 2018-02-06 & 6.4 & $24.13$ & $121.66$ & 6\\
	Ridgecrest & California & 2019-07-06 & 7.1 & $35.77$ & $-117.60$ & 13\\
	Oaxaca & Mexico & 2020-06-23 & 7.4 & $15.89$ & $-96.01$ & 2\\
	Simeonof & Alaska & 2020-07-22 & 7.8 & $55.07$ & $-158.60$ & 4\\
\end{longtable}
\endgroup

\newpage
\begingroup
\renewcommand{\arraystretch}{1.62}
\begin{longtable}{@{}p{.245\textwidth}>{\raggedright\arraybackslash}p{\dimexpr.755\textwidth-2\tabcolsep\relax}@{}}
	\caption{Stations used for the geodetic analyses.}\label{tab:stations}\\
	\toprule Earthquake & Stations\\\midrule\endfirsthead
	\toprule Earthquake & Stations\\\midrule\endhead
	Hector Mine 1999 & WHC1, WIDC\\[3pt]
	Denali 2002 & FAIR, CLGO, GNAA, ATW2\\[3pt]
	Tokachi 2003 & J008, J510, J531, J128, J521, J112, J791, J134, J138, J793, J015, J142, J144, J532, J019, J533\\[3pt]
	San Simeon 2003 & MNMC, RNCH, HUNT, MASW, LOWS, CRBT, USLO\\[3pt]
	Parkfield 2004 & POMM, HUNT, HOGS, LOWS, CRBT\\[3pt]
	Niigata 2004 & J051, J567, J240, J242\\[3pt]
	Iwate 2008 & J928, MIZU, J796, MZSW, J193, J912, J173\\[3pt]
	Dusky Sound 2009 & HAAS, LEXA, MAVL, OUS2, DUND, PYGR, BLUF\\[3pt]
	Maule 2010 & ANTC\\[3pt]
	El Mayor 2010 & P502, P499, P503, P498, P509, P492, P501, P497, P744, P481, P494, P496, IID2, P500, P066\\[3pt]
	Tohoku 2011 & J159, J922, J923, J160, J030, J908, J189, J925, J910, J191, J911, J930, J913, G145, J032, J918, J035, J037, J557, J197, J038, J040, J209, J210, J563, J041\\[3pt]
	Seddon 2013 & MAHA, WITH, CMBL\\[3pt]
	South Napa 2014 & P202, P200, P261, TRCP\\[3pt]
	Kumamoto 2016 & G065, G069, J700, G070, J464, J701, J465, J466, G071, J463, J702, J711, J093, J095, J835, J486\\[3pt]
	Pedernales 2016 & IBEC\\[3pt]
	Kaikoura 2016 & DURV, GLDB, TKHL, NLSN, MAHA, WITH, WEST, CMBL, KAIK, HANM, MRBL, LKTA, METH\\[3pt]
	Chiapas 2017 & VIL2, TNNX, OAX2, CN25\\[3pt]
	Hualien 2018 & NAAO, HUAP, SCH7, HUA3, TUNM, YENL\\[3pt]
	Ridgecrest 2019 & P594, BEPK, P597, P595, WORG, P580, CCCC, P616, P593, P569, RAMT, DTPG, P592\\[3pt]
	Oaxaca 2020 & OAX2, TNSJ\\[3pt]
	Simeonof 2020 & AC21, AB07, CDB8, AC25\\[3pt]
	\bottomrule
\end{longtable}
\endgroup

\newpage
{\small
\renewcommand{\arraystretch}{1.09}
\begin{longtable}{@{\extracolsep{\fill}}p{.22\textwidth}lrrrr@{}}
		\caption{Six-year station results shown in Figure~\ref{fig:comparison}A. Each entry is the Bayesian information criterion (BIC) for that model minus the lowest BIC among the three models; zero identifies the best fit after accounting for model complexity. In the last column, 1 indicates that a second earthquake response was fitted and 0 indicates that only the mainshock response was fitted.}\label{tab:allstations}\\
		\toprule Earthquake & Station & Exp. & Power law & Stretched exp. & Aftershock\\\midrule\endfirsthead
		\toprule Earthquake & Station & Exp. & Power law & Stretched exp. & Aftershock\\\midrule\endhead
		Hector Mine 1999 & WHC1 & 0.0 & 9.9 & 8.9 & 0\\
		& WIDC & 0.0 & 54.4 & 8.7 & 0\\
		Denali 2002 & FAIR & 113.4 & 0.0 & 1.1 & 0\\
		& CLGO & 43.4 & 0.0 & 3.2 & 0\\
		& GNAA & 153.5 & 0.6 & 0.0 & 0\\
		& ATW2 & 0.0 & 114.1 & 8.7 & 0\\
		Tokachi 2003 & J008 & 433.6 & 0.0 & 8.5 & 0\\
		& J510 & 195.2 & 0.0 & 4.1 & 0\\
		& J531 & 4.1 & 14.5 & 0.0 & 0\\
		& J128 & 377.0 & 0.0 & 6.0 & 0\\
		& J521 & 644.2 & 0.0 & 4.9 & 0\\
		& J112 & 306.8 & 8.7 & 0.0 & 0\\
		& J791 & 469.6 & 0.0 & 0.9 & 0\\
		& J134 & 726.3 & 0.0 & 8.1 & 0\\
		& J138 & 469.8 & 0.0 & 5.3 & 0\\
		& J793 & 209.7 & 0.0 & 2.6 & 0\\
		& J015 & 13.8 & 0.0 & 0.7 & 0\\
		& J142 & 880.5 & 0.0 & 8.5 & 0\\
		& J144 & 1028.9 & 0.0 & 10.3 & 0\\
		& J532 & 406.4 & 0.0 & 9.1 & 0\\
		& J019 & 1133.3 & 0.0 & 23.8 & 0\\
		& J533 & 26.2 & 0.0 & 1.0 & 0\\
		San Simeon 2003 & MNMC & 461.2 & 4.1 & 0.0 & 1\\
		& RNCH & 192.1 & 0.0 & 1.4 & 1\\
		& HUNT & 1279.0 & 40.3 & 0.0 & 1\\
		& MASW & 488.8 & 0.0 & 16.6 & 1\\
		& LOWS & 227.9 & 0.0 & 16.5 & 1\\
		& CRBT & 421.7 & 0.0 & 6.2 & 0\\
		& USLO & 45.3 & 0.0 & 1.7 & 0\\
		Parkfield 2004 & POMM & 1046.5 & 0.0 & 0.2 & 0\\
		& HUNT & 755.7 & 43.0 & 0.0 & 0\\
		& HOGS & 504.5 & 0.0 & 1.2 & 0\\
		& LOWS & 159.4 & 0.0 & 3.3 & 0\\
		& CRBT & 34.4 & 0.0 & 1.3 & 1\\
		Niigata 2004 & J051 & 0.0 & 38.0 & 17.9 & 1\\
		& J567 & 16.1 & 1.6 & 0.0 & 1\\
		& J240 & 0.4 & 7.6 & 0.0 & 1\\
		& J242 & 0.0 & 34.5 & 17.9 & 1\\
		Iwate 2008 & J928 & 2033.2 & 0.0 & 4.8 & 1\\
		& MIZU & 3865.3 & 0.0 & 12.7 & 1\\
		& J796 & 3517.6 & 0.0 & 6.0 & 1\\
		& MZSW & 2133.6 & 0.0 & 0.9 & 1\\
		& J193 & 3528.7 & 0.0 & 7.0 & 1\\
		& J912 & 2896.3 & 0.0 & 21.1 & 1\\
		& J173 & 1609.0 & 10.5 & 0.0 & 1\\
		Dusky Sound 2009 & HAAS & 0.0 & 16.3 & 11.7 & 1\\
		& LEXA & 0.0 & 13.0 & 12.9 & 1\\
		& MAVL & 240.4 & 0.0 & 1.0 & 0\\
		& OUS2 & 42.6 & 0.0 & 1.0 & 0\\
		& DUND & 19.1 & 0.5 & 0.0 & 1\\
		& PYGR & 1055.2 & 0.0 & 4.0 & 0\\
		& BLUF & 601.5 & 0.0 & 9.6 & 0\\
		Maule 2010 & ANTC & 1486.7 & 10.2 & 0.0 & 0\\
		El Mayor 2010 & P502 & 12.1 & 1.7 & 0.0 & 1\\
		& P499 & 54.0 & 3.7 & 0.0 & 1\\
		& P503 & 187.2 & 0.0 & 2.7 & 0\\
		& P498 & 63.0 & 0.6 & 0.0 & 1\\
		& P509 & 53.6 & 5.6 & 0.0 & 0\\
		& P492 & 10.9 & 0.7 & 0.0 & 1\\
		& P501 & 152.1 & 0.0 & 3.3 & 0\\
		& P497 & 265.5 & 0.0 & 6.9 & 0\\
		& P744 & 129.1 & 26.0 & 0.0 & 0\\
		& P481 & 0.0 & 2.4 & 1.9 & 1\\
		& P494 & 72.6 & 0.0 & 2.9 & 0\\
		& P496 & 99.4 & 0.0 & 4.9 & 0\\
		& IID2 & 39.5 & 5.1 & 0.0 & 0\\
		& P500 & 157.3 & 0.0 & 3.0 & 0\\
		& P066 & 61.5 & 0.0 & 0.2 & 0\\
		Tohoku 2011 & J159 & 2519.8 & 0.0 & 39.5 & 0\\
		& J922 & 4264.6 & 0.0 & 45.5 & 0\\
		& J923 & 6453.4 & 0.0 & 136.7 & 0\\
		& J160 & 2682.2 & 0.0 & 26.8 & 0\\
		& J030 & 5988.8 & 0.0 & 123.0 & 0\\
		& J908 & 3285.1 & 0.0 & 28.4 & 0\\
		& J189 & 8344.2 & 0.0 & 73.4 & 0\\
		& J925 & 6112.1 & 0.0 & 39.5 & 0\\
		& J910 & 7017.5 & 0.0 & 65.4 & 0\\
		& J191 & 9609.7 & 0.0 & 213.0 & 0\\
		& J911 & 4586.6 & 0.0 & 50.8 & 0\\
		& J930 & 6590.9 & 0.0 & 113.8 & 0\\
		& J913 & 945.6 & 0.0 & 3.6 & 0\\
		& G145 & 4707.6 & 0.0 & 52.8 & 0\\
		& J032 & 8649.7 & 0.0 & 325.7 & 0\\
		& J918 & 5641.7 & 0.0 & 10.6 & 0\\
		& J035 & 5890.4 & 0.0 & 103.9 & 0\\
		& J037 & 3627.0 & 8.7 & 0.0 & 0\\
		& J557 & 4301.1 & 0.0 & 16.9 & 0\\
		& J197 & 3470.8 & 0.0 & 49.1 & 0\\
		& J038 & 1445.1 & 0.0 & 4.2 & 0\\
		& J040 & 3016.0 & 0.0 & 26.1 & 0\\
		& J209 & 2360.4 & 0.0 & 28.2 & 0\\
		& J210 & 1687.6 & 0.5 & 0.0 & 0\\
		& J563 & 1924.5 & 0.0 & 21.5 & 0\\
		& J041 & 1098.2 & 0.0 & 7.1 & 0\\
		Seddon 2013 & MAHA & 56.6 & 21.9 & 0.0 & 1\\
		& WITH & 1520.2 & 58.1 & 0.0 & 1\\
		& CMBL & 3373.1 & 0.0 & 3.2 & 1\\
		South Napa 2014 & P202 & 9.8 & 0.0 & 1.2 & 0\\
		& P200 & 0.0 & 9.2 & 8.9 & 0\\
		& P261 & 30.2 & 0.2 & 0.0 & 0\\
		& TRCP & 0.0 & 1.8 & 2.5 & 0\\
		Kumamoto 2016 & G065 & 0.0 & 22.4 & 9.0 & 0\\
		& G069 & 45.3 & 13.3 & 0.0 & 0\\
		& J700 & 102.2 & 39.8 & 0.0 & 0\\
		& G070 & 67.8 & 59.3 & 0.0 & 0\\
		& J464 & 6.4 & 2.0 & 0.0 & 0\\
		& J701 & 825.7 & 0.0 & 8.3 & 0\\
		& J465 & 331.7 & 4.8 & 0.0 & 0\\
		& J466 & 366.9 & 0.0 & 19.1 & 0\\
		& G071 & 23.1 & 0.0 & 1.7 & 0\\
		& J463 & 0.0 & 20.5 & 9.0 & 0\\
		& J702 & 291.7 & 0.0 & 3.1 & 0\\
		& J711 & 0.0 & 7.2 & 7.7 & 0\\
		& J093 & 245.7 & 0.0 & 18.2 & 0\\
		& J095 & 0.0 & 6.1 & 6.1 & 1\\
		& J835 & 0.0 & 9.3 & 9.0 & 0\\
		& J486 & 0.0 & 189.2 & 9.0 & 0\\
		Pedernales 2016 & IBEC & 0.0 & 7.7 & 1.6 & 0\\
		Kaikoura 2016 & DURV & 0.0 & 87.3 & 9.0 & 0\\
		& GLDB & 13.9 & 10.9 & 0.0 & 0\\
		& TKHL & 118.0 & 0.0 & 16.6 & 0\\
		& NLSN & 0.0 & 84.1 & 9.0 & 0\\
		& MAHA & 0.0 & 144.2 & 9.0 & 0\\
		& WITH & 309.3 & 60.0 & 0.0 & 0\\
		& WEST & 688.7 & 10.0 & 0.0 & 0\\
		& CMBL & 3027.4 & 4.7 & 0.0 & 0\\
		& KAIK & 4484.2 & 8.7 & 0.0 & 0\\
		& HANM & 701.7 & 5.9 & 0.0 & 0\\
		& MRBL & 317.7 & 1.5 & 0.0 & 0\\
		& LKTA & 173.2 & 2.2 & 0.0 & 0\\
		& METH & 0.0 & 14.7 & 9.0 & 0\\
		Chiapas 2017 & VIL2 & 0.0 & 7.9 & 6.2 & 0\\
		& TNNX & 0.0 & 4.5 & 3.1 & 1\\
		& OAX2 & 31.1 & 0.0 & 2.6 & 1\\
		& CN25 & 22.0 & 1.0 & 0.0 & 1\\
		Hualien 2018 & NAAO & 12.6 & 0.0 & 0.4 & 1\\
		& HUAP & 65.6 & 0.0 & 1.5 & 0\\
		& SCH7 & 560.9 & 0.0 & 5.0 & 0\\
		& HUA3 & 317.7 & 0.0 & 4.5 & 0\\
		& TUNM & 0.0 & 9.7 & 6.9 & 1\\
		& YENL & 0.0 & 19.8 & 8.9 & 0\\
		Ridgecrest 2019 & P594 & 396.8 & 0.0 & 4.3 & 0\\
		& BEPK & 116.2 & 7.7 & 0.0 & 0\\
		& P597 & 255.3 & 0.0 & 0.2 & 0\\
		& P595 & 454.9 & 11.3 & 0.0 & 0\\
		& WORG & 0.2 & 0.0 & 0.3 & 0\\
		& P580 & 441.7 & 0.0 & 4.7 & 0\\
		& CCCC & 262.2 & 5.5 & 0.0 & 0\\
		& P616 & 10.7 & 5.3 & 0.0 & 0\\
		& P593 & 10.8 & 0.0 & 2.0 & 0\\
		& P569 & 0.0 & 7.4 & 5.3 & 0\\
		& RAMT & 84.0 & 5.1 & 0.0 & 0\\
		& DTPG & 36.4 & 5.8 & 0.0 & 0\\
		& P592 & 7.8 & 0.7 & 0.0 & 0\\
		Oaxaca 2020 & OAX2 & 0.0 & 18.9 & 11.8 & 1\\
		& TNSJ & 359.8 & 0.0 & 3.9 & 0\\
		Simeonof 2020 & AC21 & 317.8 & 0.7 & 0.0 & 1\\
		& AB07 & 110.6 & 1.2 & 0.0 & 1\\
		& CDB8 & 0.0 & 21.6 & 17.0 & 1\\
		& AC25 & 0.0 & 14.4 & 14.7 & 1\\
		\bottomrule\end{longtable}}

\begin{figure}\centering\includegraphics[width=\textwidth,height=.73\textheight,keepaspectratio]{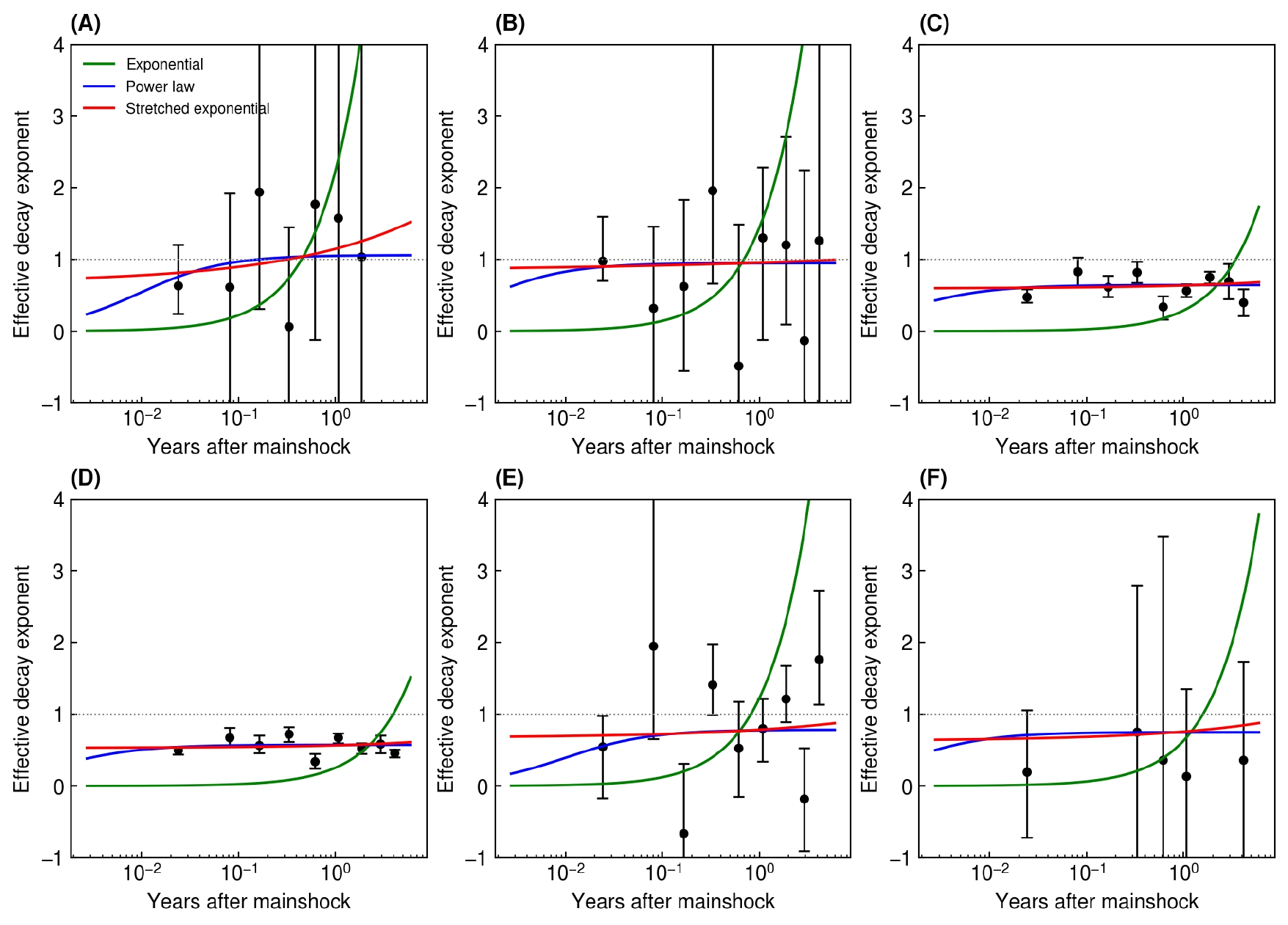}\caption{Stability of the power-law exponent from a group of selected stations: (A) HUNT and (B) POMM, Parkfield; (C) J557 and (D) J191, Tohoku; (E) MRBL, Kaikoura; (F) J465, Kumamoto. Error bars represent 95\% confidence intervals. Curves represent the fitted slopes. The dotted line marks 1/t decay. These plots show that in some cases like (A), (B), (E) and (F), the exponent of the power law is not well constrained.}\end{figure}

\begin{figure}[p]\centering\includegraphics[width=\textwidth,height=.74\textheight,keepaspectratio]{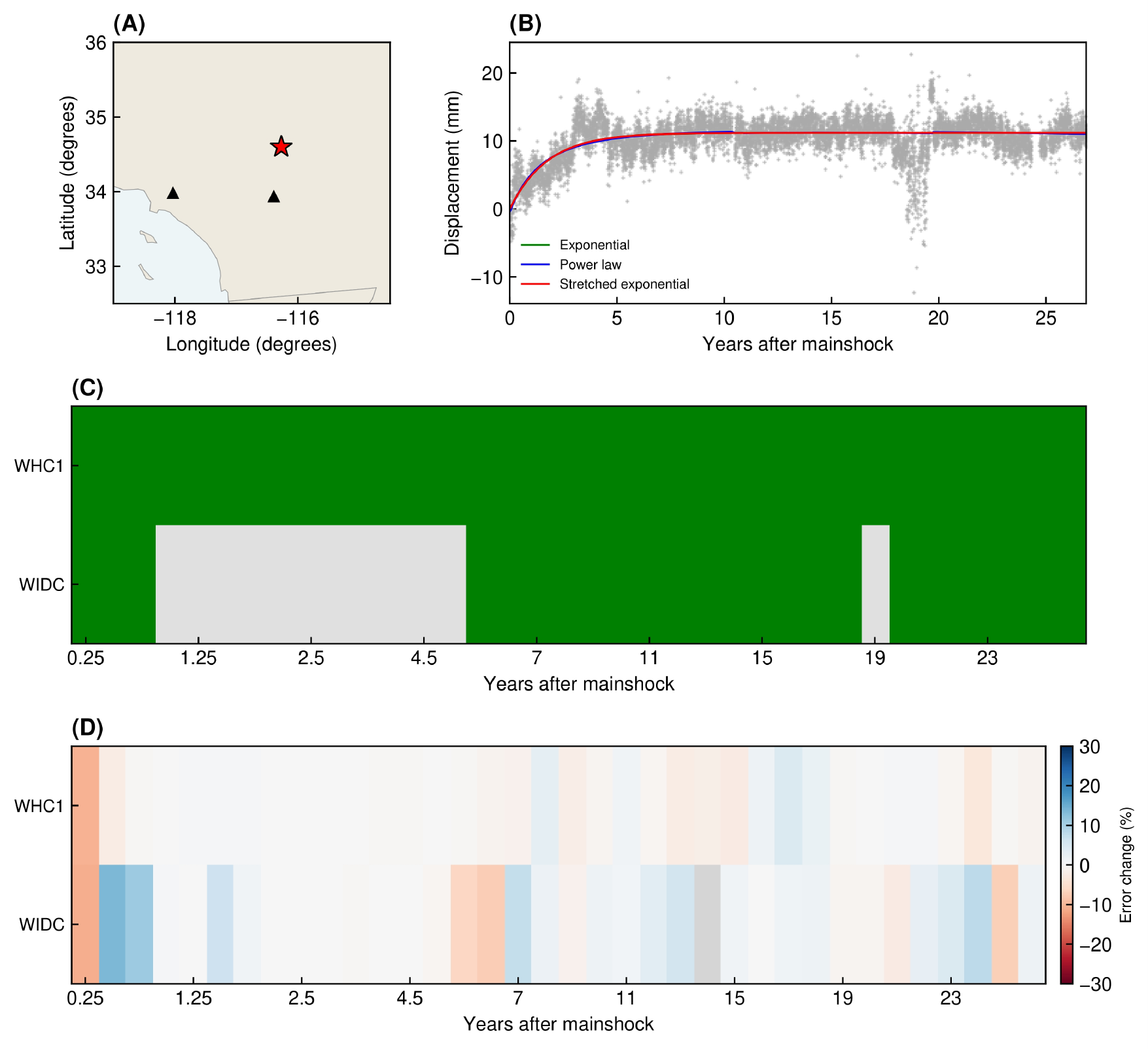}\caption{Post-seismic relaxation modeling after the Hector Mine 1999 earthquake, California, USA. (A) Black triangles represent the employed GNSS stations; the red star marks the epicenter. (B) East displacement at station WIDC with the three fits; seasonal, secular, coseismic slip and step terms are removed. (C) Preferred model at each station, requiring a BIC lead greater than 3; gray is unresolved and white unavailable. Green denotes the exponential, blue the power law and red the stretched exponential. (D) Stretched-exponential prediction error relative to the power law: red favors the stretched exponential, blue favors the power law, and grey indicates that the comparison is unavailable. Stations are listed in order from north to south.}\end{figure}

\clearpage\begin{figure}[p]\centering\includegraphics[width=\textwidth,height=.74\textheight,keepaspectratio]{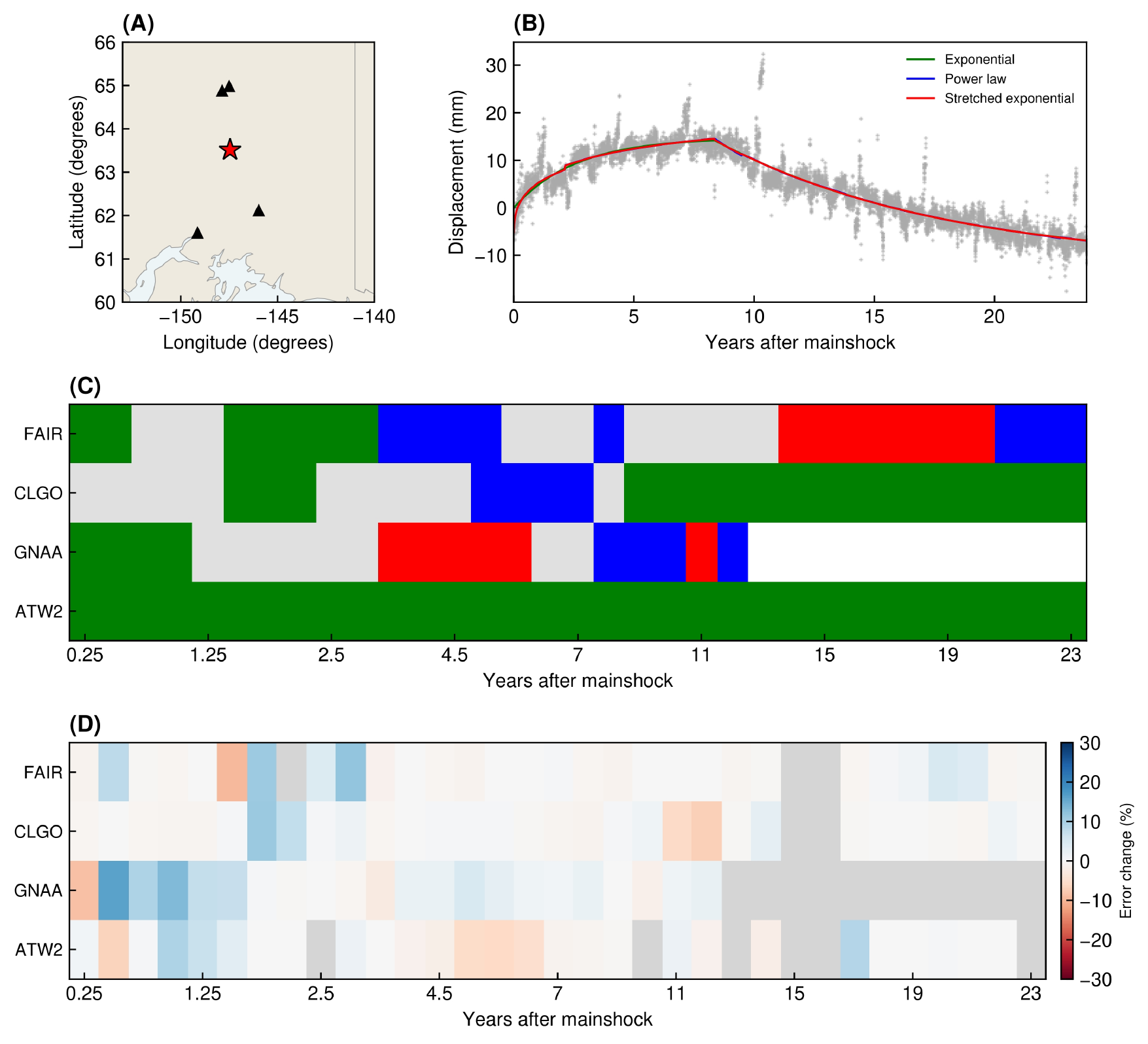}\caption{Post-seismic relaxation modeling after the Denali 2002 earthquake, Alaska, USA. (A) Black triangles represent the employed GNSS stations; the red star marks the epicenter. (B) East displacement at station FAIR with the three fits; seasonal, secular, coseismic slip and step terms are removed. (C) Preferred model at each station, requiring a BIC lead greater than 3; gray is unresolved and white unavailable. Green denotes the exponential, blue the power law and red the stretched exponential. (D) Stretched-exponential prediction error relative to the power law: red favors the stretched exponential, blue favors the power law, and grey indicates that the comparison is unavailable. Stations are listed in order from north to south.}\end{figure}

\clearpage\begin{figure}[p]\centering\includegraphics[width=\textwidth,height=.74\textheight,keepaspectratio]{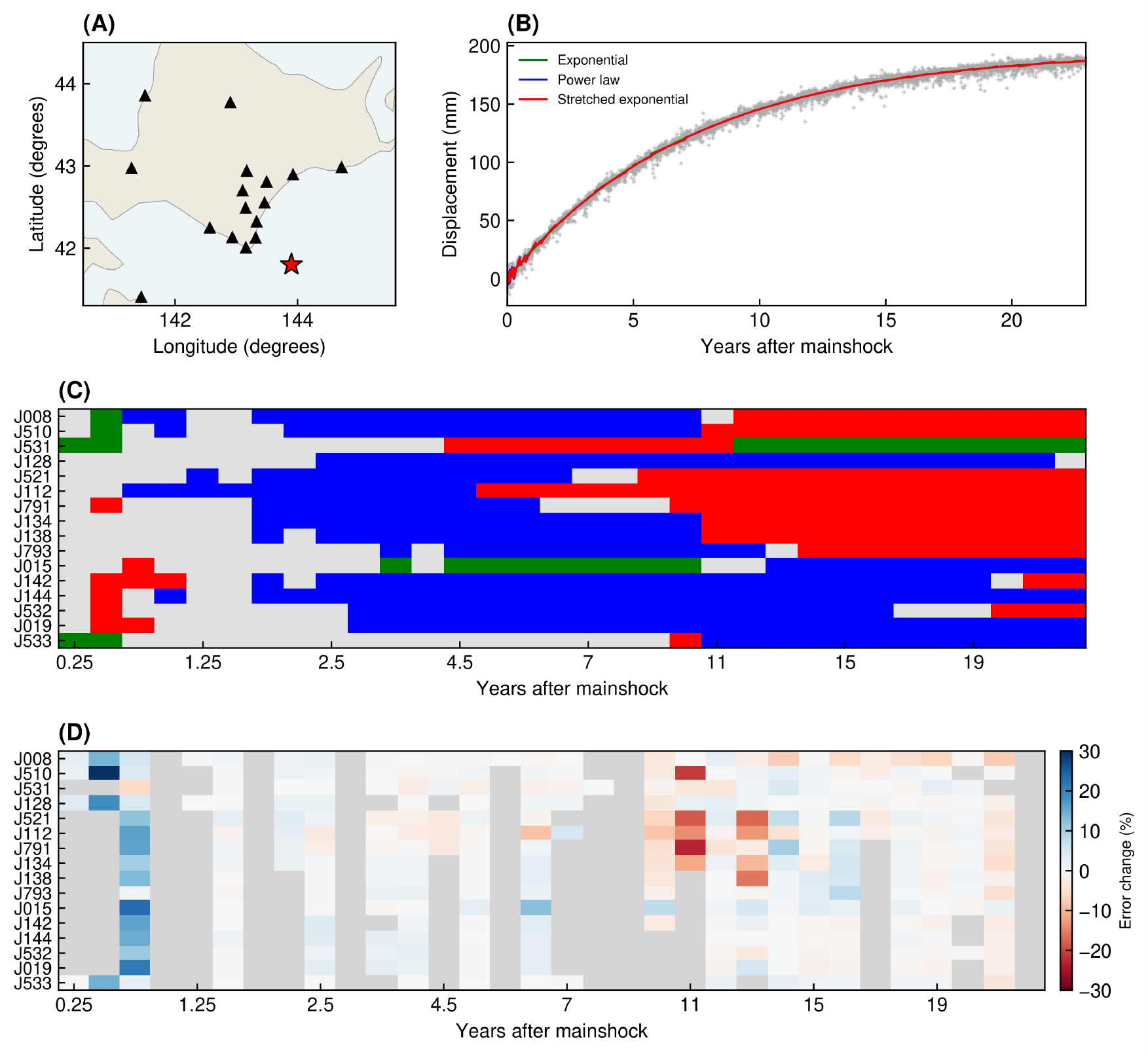}\caption{Post-seismic relaxation modeling after the Tokachi 2003 earthquake, Japan. (A) Black triangles represent the employed GNSS stations; the red star marks the epicenter. (B) East displacement at station J532 with the three fits; seasonal, secular, coseismic slip and step terms are removed. (C) Preferred model at each station, requiring a BIC lead greater than 3; gray is unresolved and white unavailable. Green denotes the exponential, blue the power law and red the stretched exponential. (D) Stretched-exponential prediction error relative to the power law: red favors the stretched exponential, blue favors the power law, and grey indicates that the comparison is unavailable. Stations are listed in order from north to south.}\end{figure}

\clearpage\begin{figure}[p]\centering\includegraphics[width=\textwidth,height=.74\textheight,keepaspectratio]{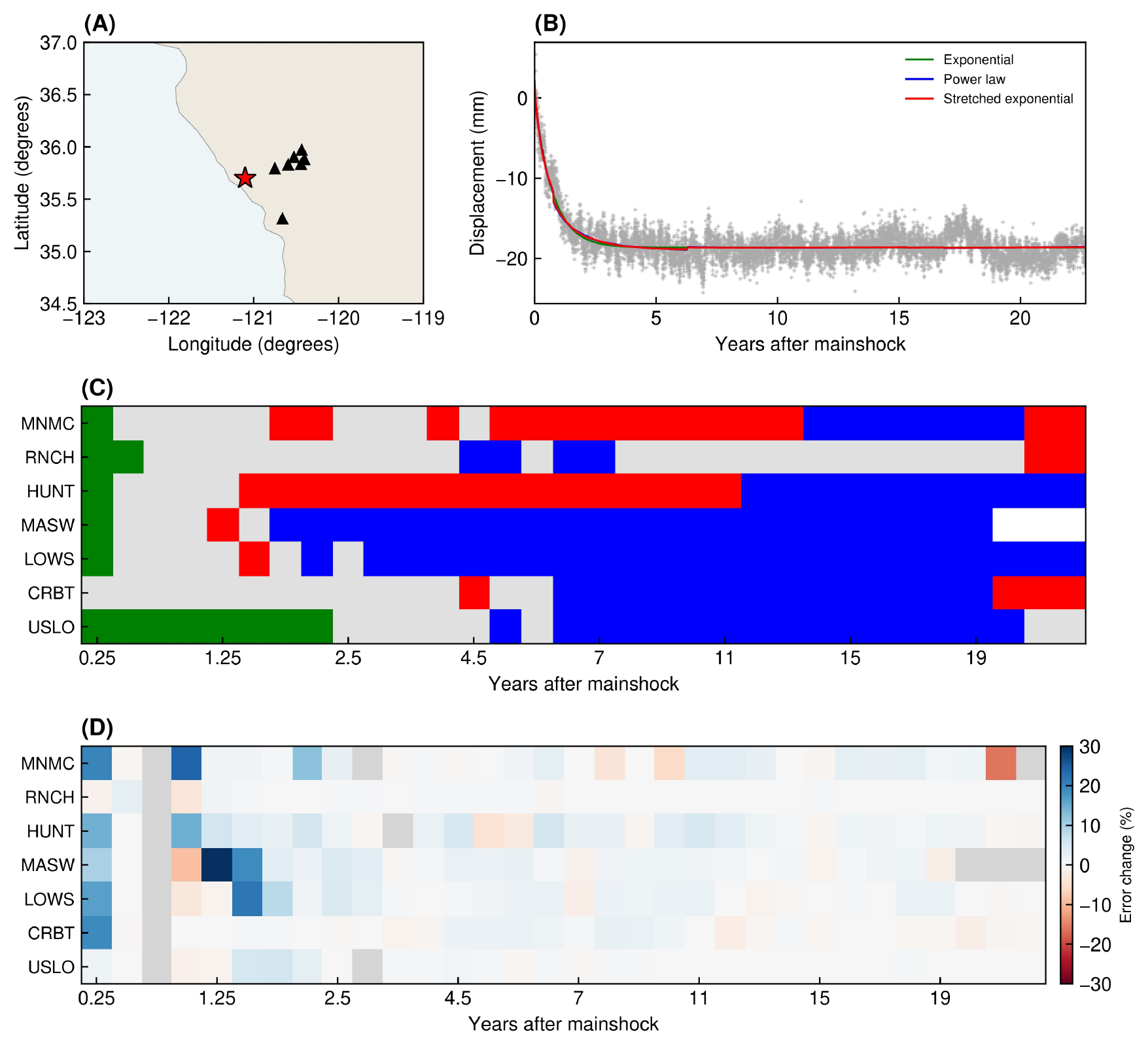}\caption{Post-seismic relaxation modeling after the San Simeon 2003 earthquake, California, USA. (A) Black triangles represent the employed GNSS stations; the red star marks the epicenter. (B) East displacement at station CRBT with the three fits; seasonal, secular, coseismic slip and step terms are removed. (C) Preferred model at each station, requiring a BIC lead greater than 3; gray is unresolved and white unavailable. Green denotes the exponential, blue the power law and red the stretched exponential. (D) Stretched-exponential prediction error relative to the power law: red favors the stretched exponential, blue favors the power law, and grey indicates that the comparison is unavailable. Stations are listed in order from north to south.}\end{figure}

\clearpage\begin{figure}[p]\centering\includegraphics[width=\textwidth,height=.74\textheight,keepaspectratio]{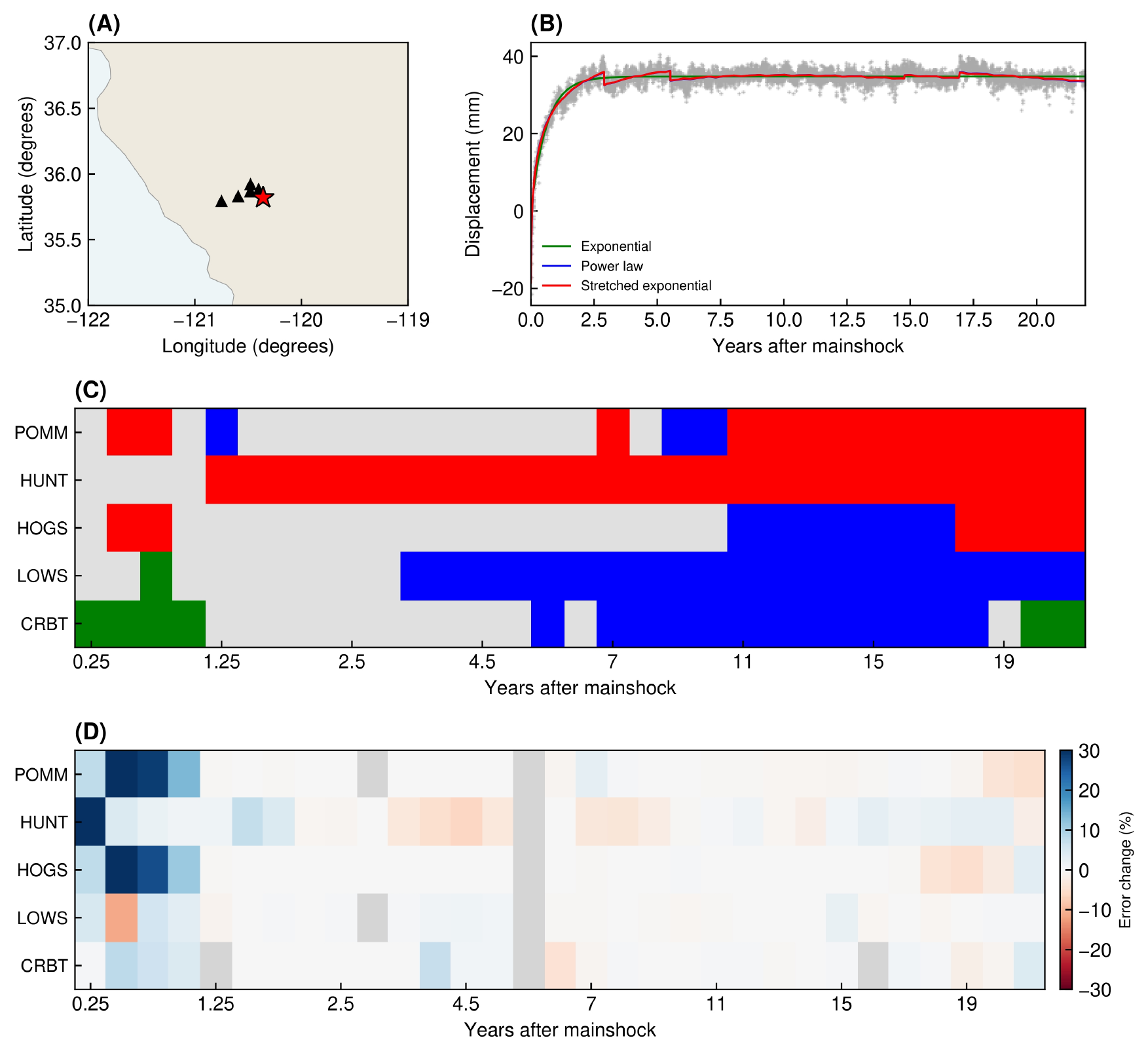}\caption{Post-seismic relaxation modeling after the Parkfield 2004 earthquake, California, USA. (A) Black triangles represent the employed GNSS stations; the red star marks the epicenter. (B) East displacement at station HUNT with the three fits; seasonal, secular, coseismic slip and step terms are removed. (C) Preferred model at each station, requiring a BIC lead greater than 3; gray is unresolved and white unavailable. Green denotes the exponential, blue the power law and red the stretched exponential. (D) Stretched-exponential prediction error relative to the power law: red favors the stretched exponential, blue favors the power law, and grey indicates that the comparison is unavailable. Stations are listed in order from north to south.}\end{figure}

\clearpage\begin{figure}[p]\centering\includegraphics[width=\textwidth,height=.74\textheight,keepaspectratio]{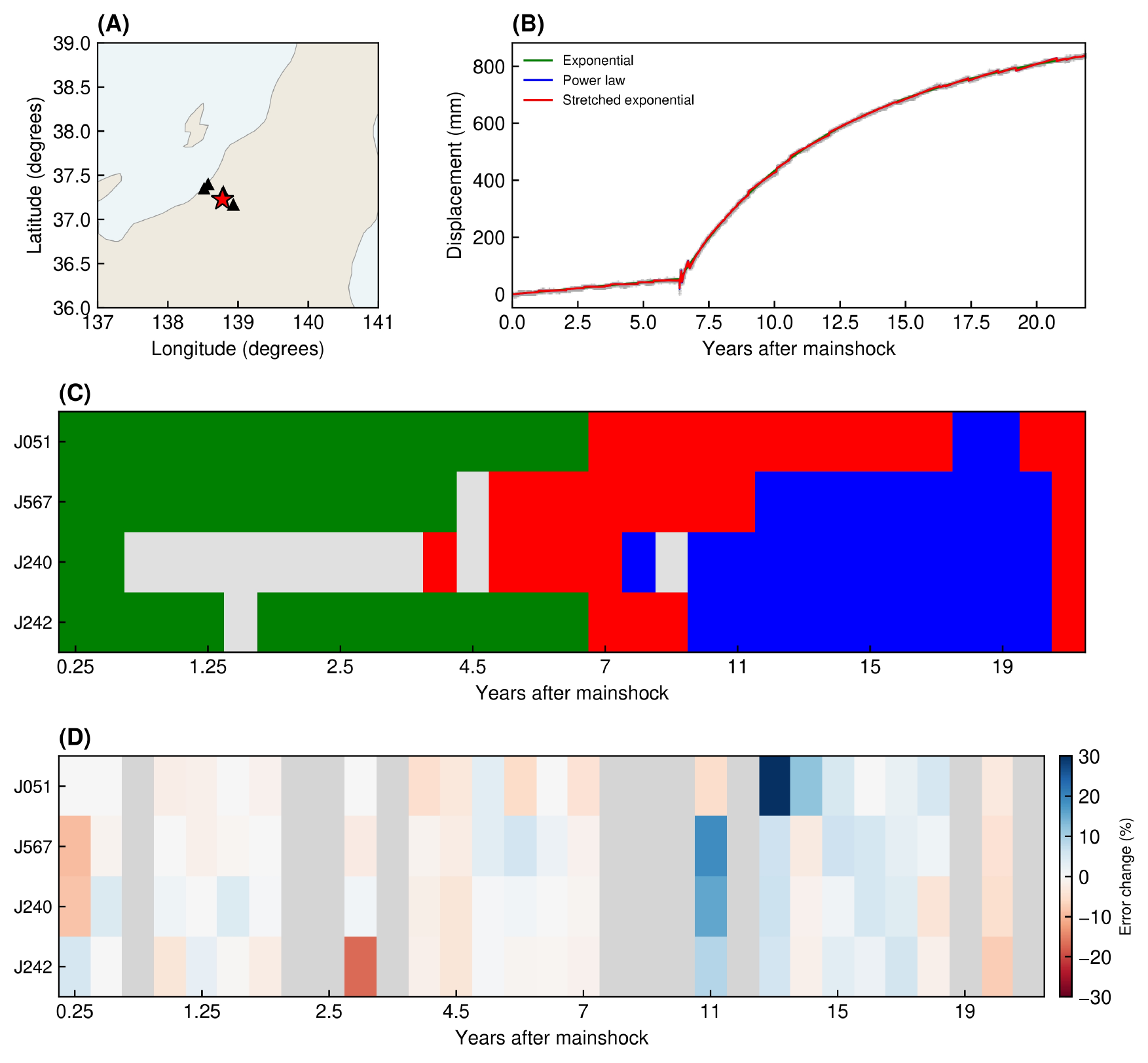}\caption{Post-seismic relaxation modeling after the Niigata 2004 earthquake, Japan. (A) Black triangles represent the employed GNSS stations; the red star marks the epicenter. (B) East displacement at station J240 with the three fits; seasonal, secular, coseismic slip and step terms are removed. (C) Preferred model at each station, requiring a BIC lead greater than 3; gray is unresolved and white unavailable. Green denotes the exponential, blue the power law and red the stretched exponential. (D) Stretched-exponential prediction error relative to the power law: red favors the stretched exponential, blue favors the power law, and grey indicates that the comparison is unavailable. Stations are listed in order from north to south.}\end{figure}

\clearpage\begin{figure}[p]\centering\includegraphics[width=\textwidth,height=.74\textheight,keepaspectratio]{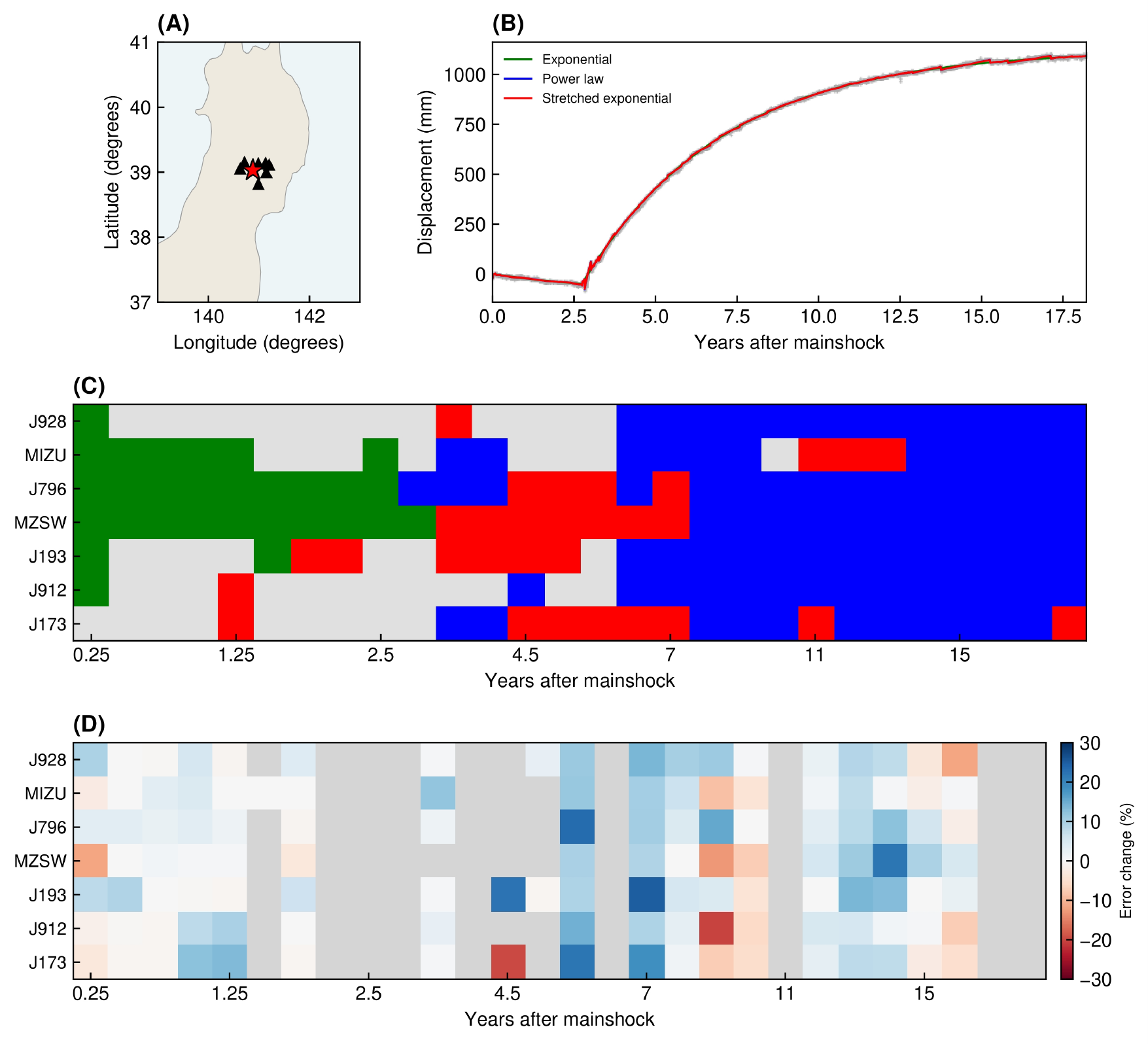}\caption{Post-seismic relaxation modeling after the Iwate 2008 earthquake, Japan. (A) Black triangles represent the employed GNSS stations; the red star marks the epicenter. (B) East displacement at station J796 with the three fits; seasonal, secular, coseismic slip and step terms are removed. (C) Preferred model at each station, requiring a BIC lead greater than 3; gray is unresolved and white unavailable. Green denotes the exponential, blue the power law and red the stretched exponential. (D) Stretched-exponential prediction error relative to the power law: red favors the stretched exponential, blue favors the power law, and grey indicates that the comparison is unavailable. Stations are listed in order from north to south.}\end{figure}

\clearpage\begin{figure}[p]\centering\includegraphics[width=\textwidth,height=.74\textheight,keepaspectratio]{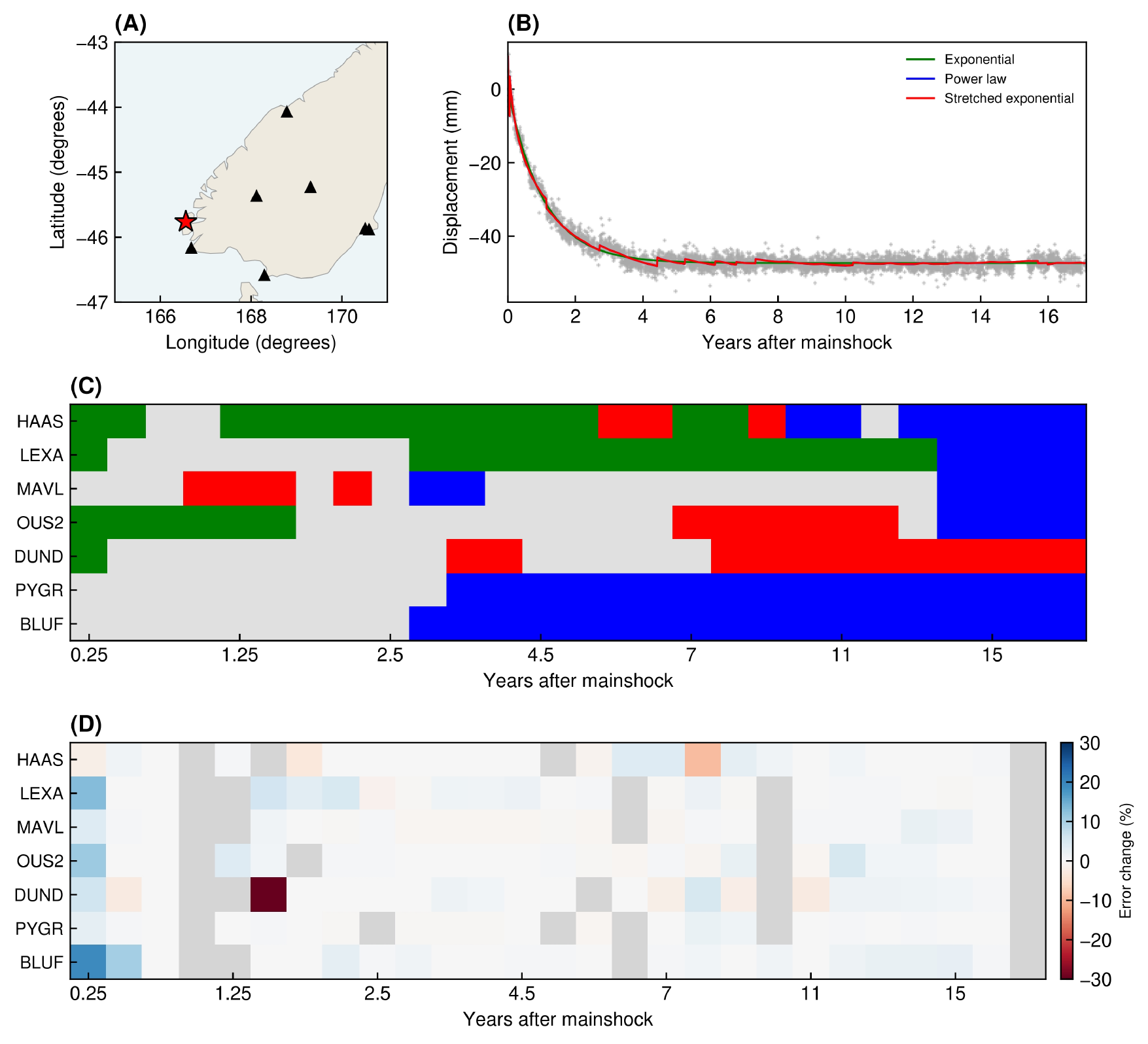}\caption{Post-seismic relaxation modeling after the Dusky Sound 2009 earthquake, New Zealand. (A) Black triangles represent the employed GNSS stations; the red star marks the epicenter. (B) East displacement at station PYGR with the three fits; seasonal, secular, coseismic slip and step terms are removed. (C) Preferred model at each station, requiring a BIC lead greater than 3; gray is unresolved and white unavailable. Green denotes the exponential, blue the power law and red the stretched exponential. (D) Stretched-exponential prediction error relative to the power law: red favors the stretched exponential, blue favors the power law, and grey indicates that the comparison is unavailable. Stations are listed in order from north to south.}\end{figure}

\clearpage\begin{figure}[p]\centering\includegraphics[width=\textwidth,height=.74\textheight,keepaspectratio]{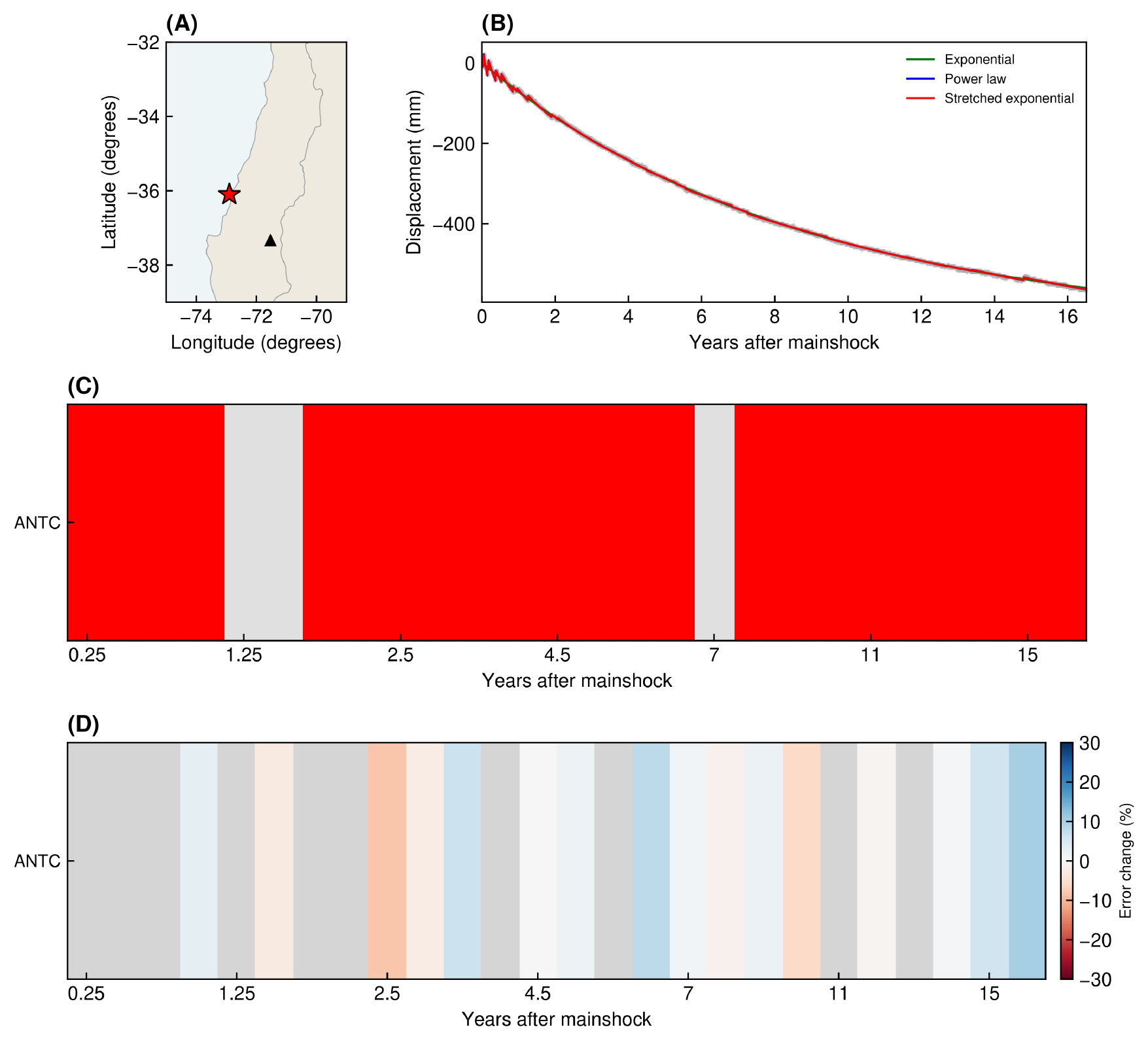}\caption{Post-seismic relaxation modeling after the Maule 2010 earthquake, Chile. (A) Black triangles represent the employed GNSS stations; the red star marks the epicenter. (B) East displacement at station ANTC with the three fits; seasonal, secular, coseismic slip and step terms are removed. (C) Preferred model at each station, requiring a BIC lead greater than 3; gray is unresolved and white unavailable. Green denotes the exponential, blue the power law and red the stretched exponential. (D) Stretched-exponential prediction error relative to the power law: red favors the stretched exponential, blue favors the power law, and grey indicates that the comparison is unavailable. Stations are listed in order from north to south.}\end{figure}

\clearpage\begin{figure}[p]\centering\includegraphics[width=\textwidth,height=.74\textheight,keepaspectratio]{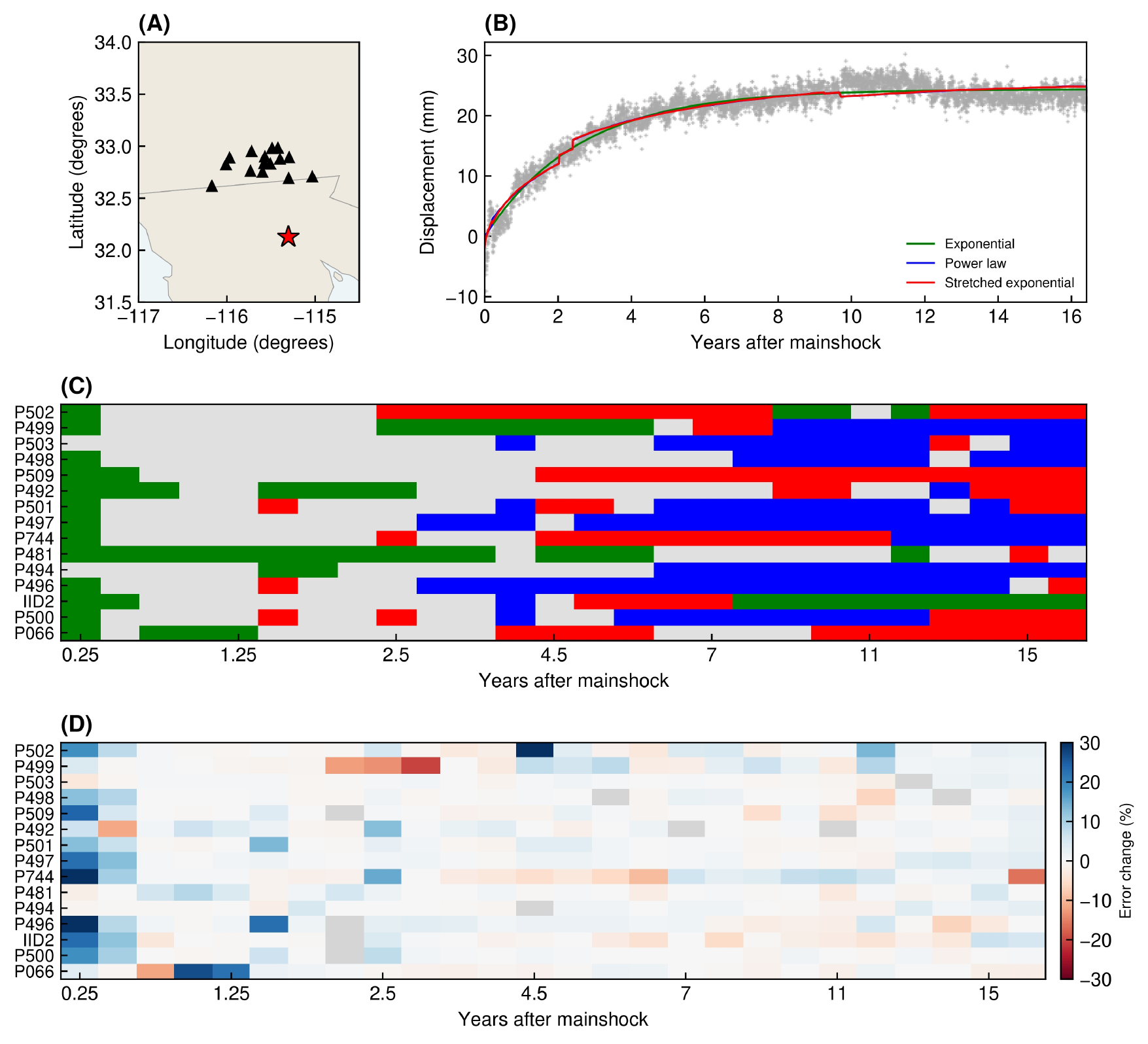}\caption{Post-seismic relaxation modeling after the El Mayor 2010 earthquake, Mexico. (A) Black triangles represent the employed GNSS stations; the red star marks the epicenter. (B) East displacement at station P500 with the three fits; seasonal, secular, coseismic slip and step terms are removed. (C) Preferred model at each station, requiring a BIC lead greater than 3; gray is unresolved and white unavailable. Green denotes the exponential, blue the power law and red the stretched exponential. (D) Stretched-exponential prediction error relative to the power law: red favors the stretched exponential, blue favors the power law, and grey indicates that the comparison is unavailable. Stations are listed in order from north to south.}\end{figure}

\clearpage\begin{figure}[p]\centering\includegraphics[width=\textwidth,height=.74\textheight,keepaspectratio]{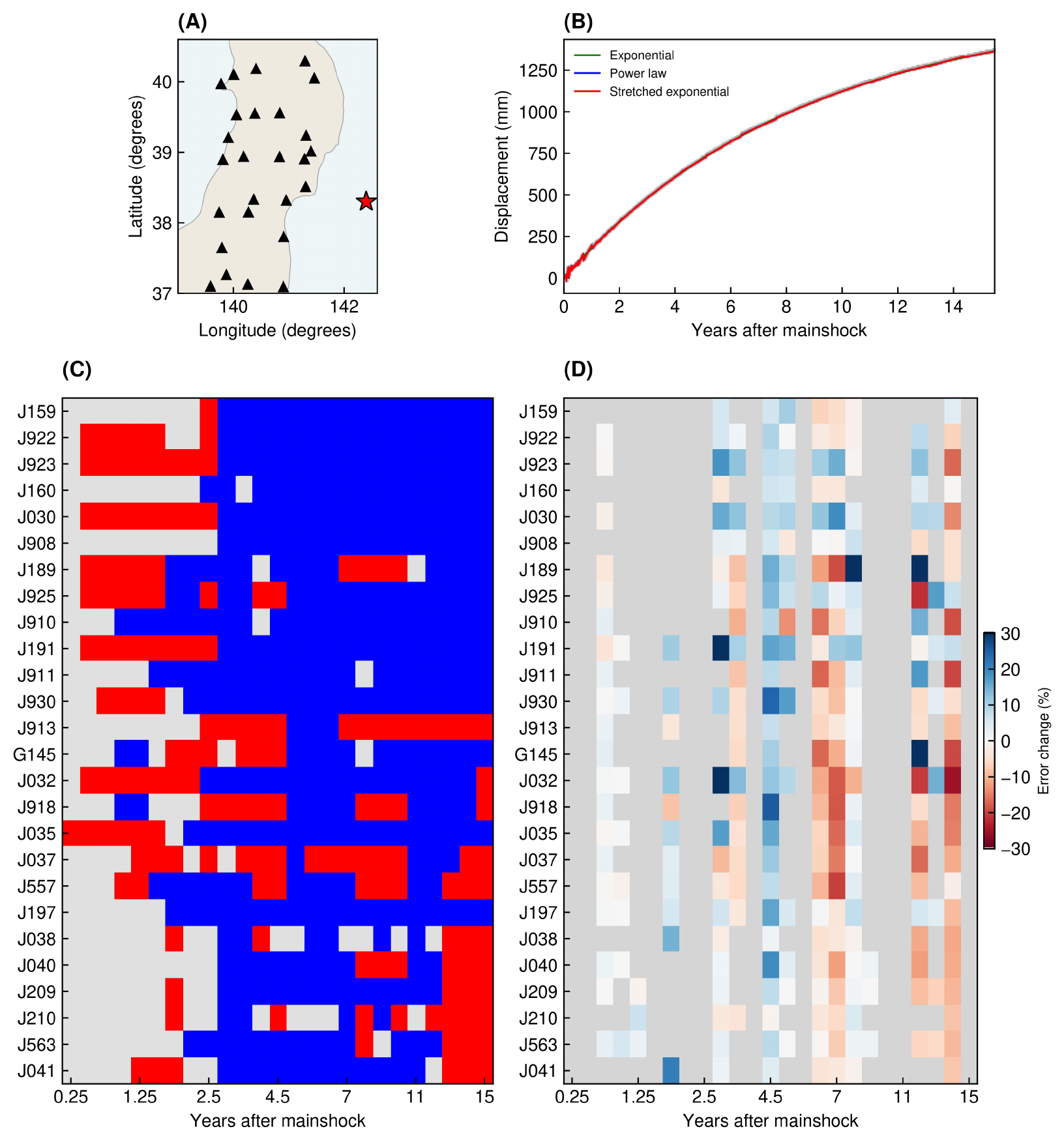}\caption{Post-seismic relaxation modeling after the Tohoku-Oki 2011 earthquake, Japan. (A) Black triangles represent the employed GNSS stations; the red star marks the epicenter. (B) East displacement at station J918 with the three fits; seasonal, secular, coseismic slip and step terms are removed. (C) Preferred model at each station, requiring a BIC lead greater than 3; gray is unresolved and white unavailable. Green denotes the exponential, blue the power law and red the stretched exponential. (D) Stretched-exponential prediction error relative to the power law: red favors the stretched exponential, blue favors the power law, and grey indicates that the comparison is unavailable. Stations are listed in order from north to south.}\end{figure}

\clearpage\begin{figure}[p]\centering\includegraphics[width=\textwidth,height=.74\textheight,keepaspectratio]{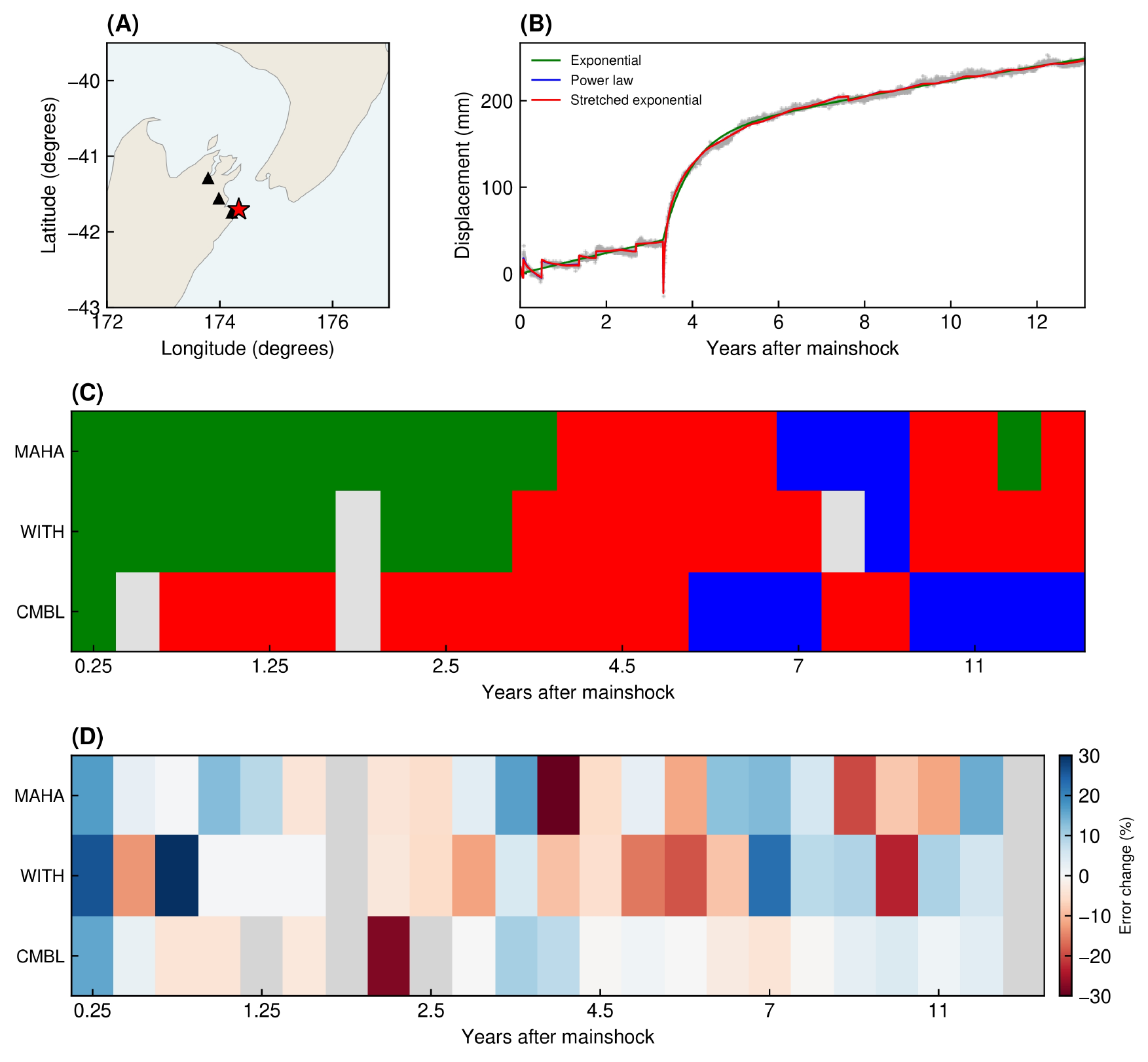}\caption{Post-seismic relaxation modeling after the Seddon 2013 earthquake, New Zealand. (A) Black triangles represent the employed GNSS stations; the red star marks the epicenter. (B) East displacement at station CMBL with the three fits; seasonal, secular, coseismic slip and step terms are removed. (C) Preferred model at each station, requiring a BIC lead greater than 3; gray is unresolved and white unavailable. Green denotes the exponential, blue the power law and red the stretched exponential. (D) Stretched-exponential prediction error relative to the power law: red favors the stretched exponential, blue favors the power law, and grey indicates that the comparison is unavailable. Stations are listed in order from north to south.}\end{figure}

\clearpage\begin{figure}[p]\centering\includegraphics[width=\textwidth,height=.74\textheight,keepaspectratio]{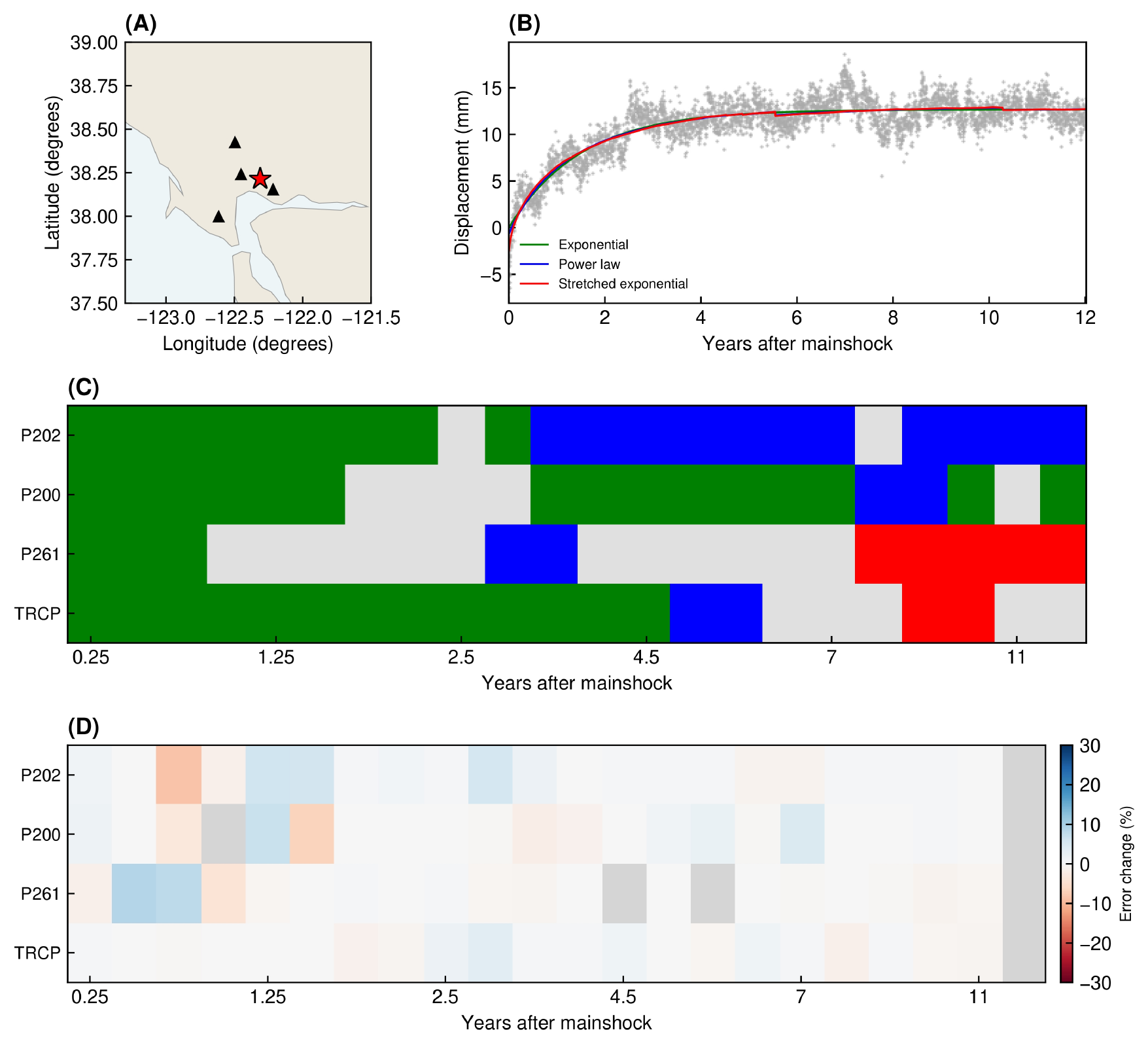}\caption{Post-seismic relaxation modeling after the South Napa 2014 earthquake, California, USA. (A) Black triangles represent the employed GNSS stations; the red star marks the epicenter. (B) East displacement at station P261 with the three fits; seasonal, secular, coseismic slip and step terms are removed. (C) Preferred model at each station, requiring a BIC lead greater than 3; gray is unresolved and white unavailable. Green denotes the exponential, blue the power law and red the stretched exponential. (D) Stretched-exponential prediction error relative to the power law: red favors the stretched exponential, blue favors the power law, and grey indicates that the comparison is unavailable. Stations are listed in order from north to south.}\end{figure}

\clearpage\begin{figure}[p]\centering\includegraphics[width=\textwidth,height=.74\textheight,keepaspectratio]{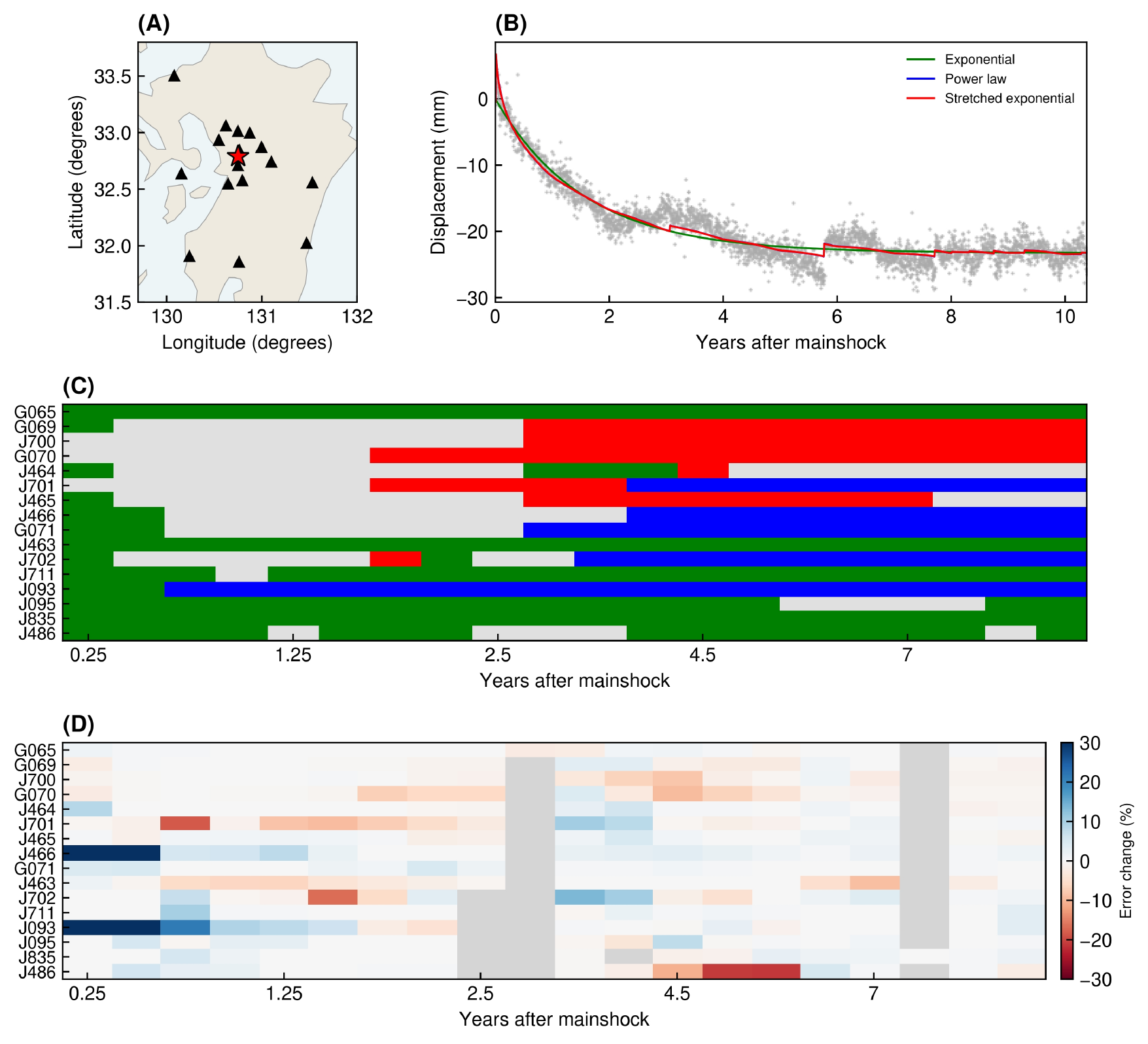}\caption{Post-seismic relaxation modeling after the Kumamoto 2016 earthquake, Japan. (A) Black triangles represent the employed GNSS stations; the red star marks the epicenter. (B) East displacement at station J465 with the three fits; seasonal, secular, coseismic slip and step terms are removed. (C) Preferred model at each station, requiring a BIC lead greater than 3; gray is unresolved and white unavailable. Green denotes the exponential, blue the power law and red the stretched exponential. (D) Stretched-exponential prediction error relative to the power law: red favors the stretched exponential, blue favors the power law, and grey indicates that the comparison is unavailable. Stations are listed in order from north to south.}\end{figure}

\clearpage\begin{figure}[p]\centering\includegraphics[width=\textwidth,height=.74\textheight,keepaspectratio]{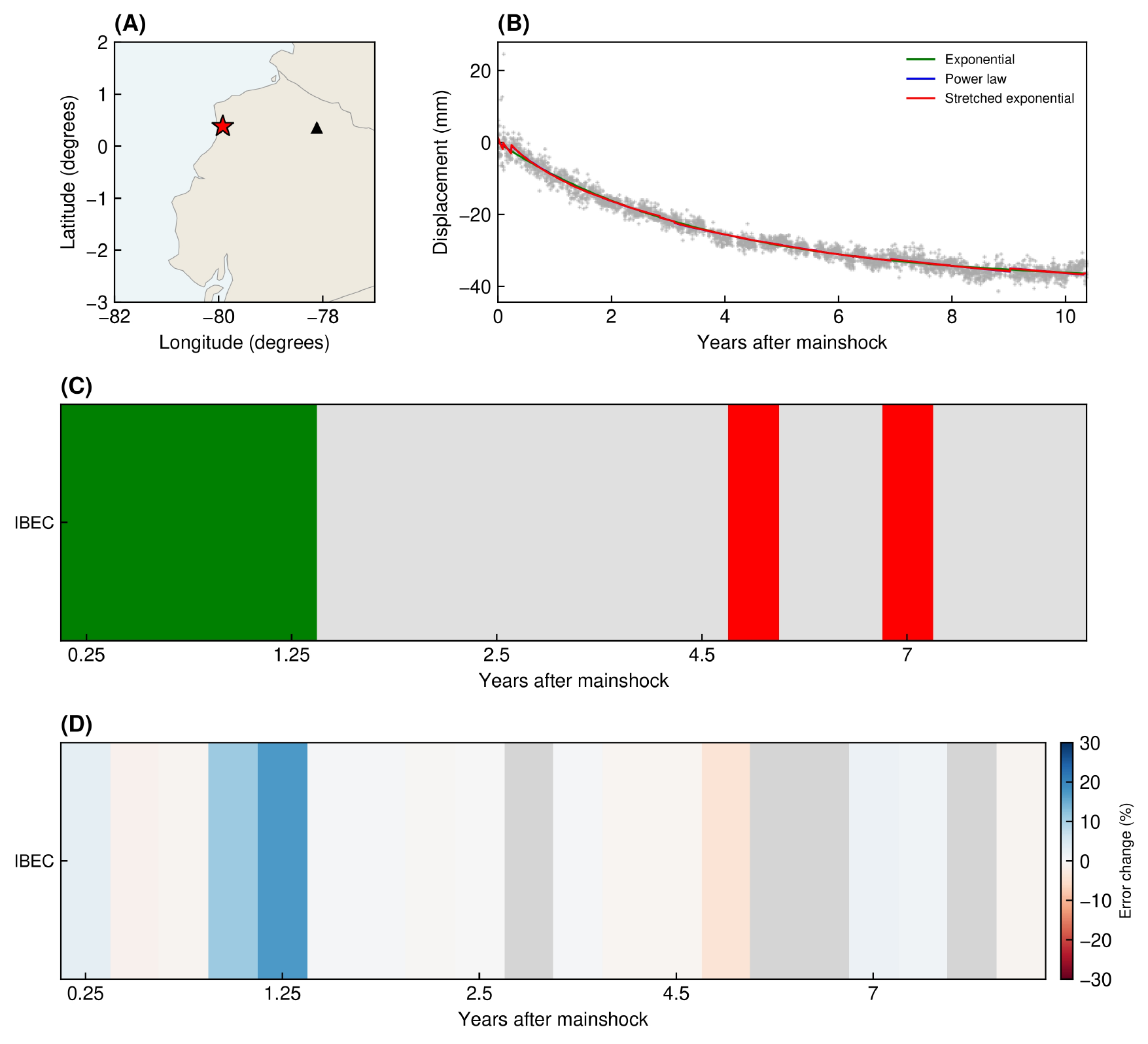}\caption{Post-seismic relaxation modeling after the Pedernales 2016 earthquake, Ecuador. (A) Black triangles represent the employed GNSS stations; the red star marks the epicenter. (B) East displacement at station IBEC with the three fits; seasonal, secular, coseismic slip and step terms are removed. (C) Preferred model at each station, requiring a BIC lead greater than 3; gray is unresolved and white unavailable. Green denotes the exponential, blue the power law and red the stretched exponential. (D) Stretched-exponential prediction error relative to the power law: red favors the stretched exponential, blue favors the power law, and grey indicates that the comparison is unavailable. Stations are listed in order from north to south.}\end{figure}

\clearpage\begin{figure}[p]\centering\includegraphics[width=\textwidth,height=.74\textheight,keepaspectratio]{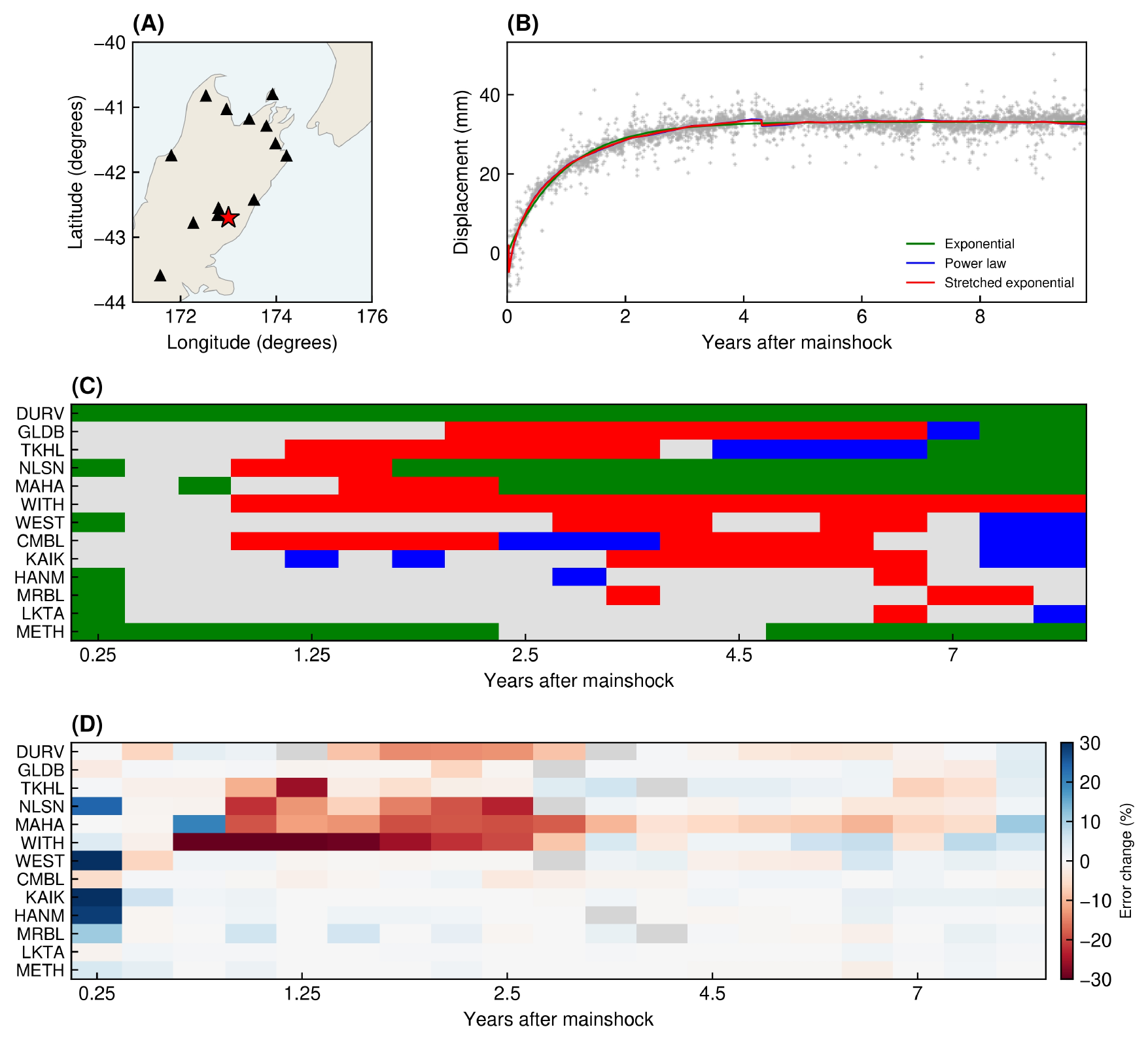}\caption{Post-seismic relaxation modeling after the Kaikoura 2016 earthquake, New Zealand. (A) Black triangles represent the employed GNSS stations; the red star marks the epicenter. (B) East displacement at station MRBL with the three fits; seasonal, secular, coseismic slip and step terms are removed. (C) Preferred model at each station, requiring a BIC lead greater than 3; gray is unresolved and white unavailable. Green denotes the exponential, blue the power law and red the stretched exponential. (D) Stretched-exponential prediction error relative to the power law: red favors the stretched exponential, blue favors the power law, and grey indicates that the comparison is unavailable. Stations are listed in order from north to south.}\end{figure}

\clearpage\begin{figure}[p]\centering\includegraphics[width=\textwidth,height=.74\textheight,keepaspectratio]{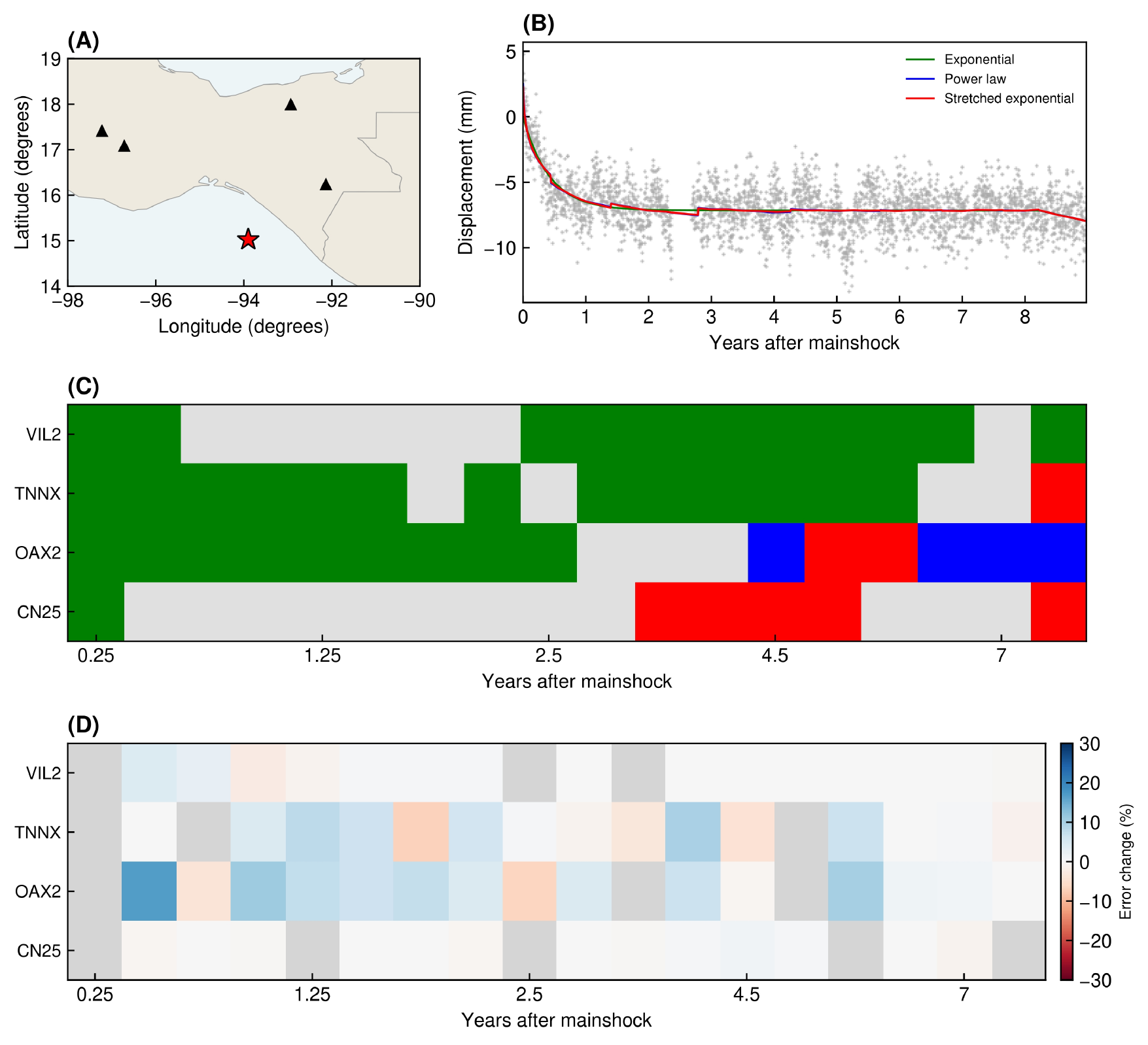}\caption{Post-seismic relaxation modeling after the Chiapas 2017 earthquake, Mexico. (A) Black triangles represent the employed GNSS stations; the red star marks the epicenter. (B) East displacement at station CN25 with the three fits; seasonal, secular, coseismic slip and step terms are removed. (C) Preferred model at each station, requiring a BIC lead greater than 3; gray is unresolved and white unavailable. Green denotes the exponential, blue the power law and red the stretched exponential. (D) Stretched-exponential prediction error relative to the power law: red favors the stretched exponential, blue favors the power law, and grey indicates that the comparison is unavailable. Stations are listed in order from north to south.}\end{figure}

\clearpage\begin{figure}[p]\centering\includegraphics[width=\textwidth,height=.74\textheight,keepaspectratio]{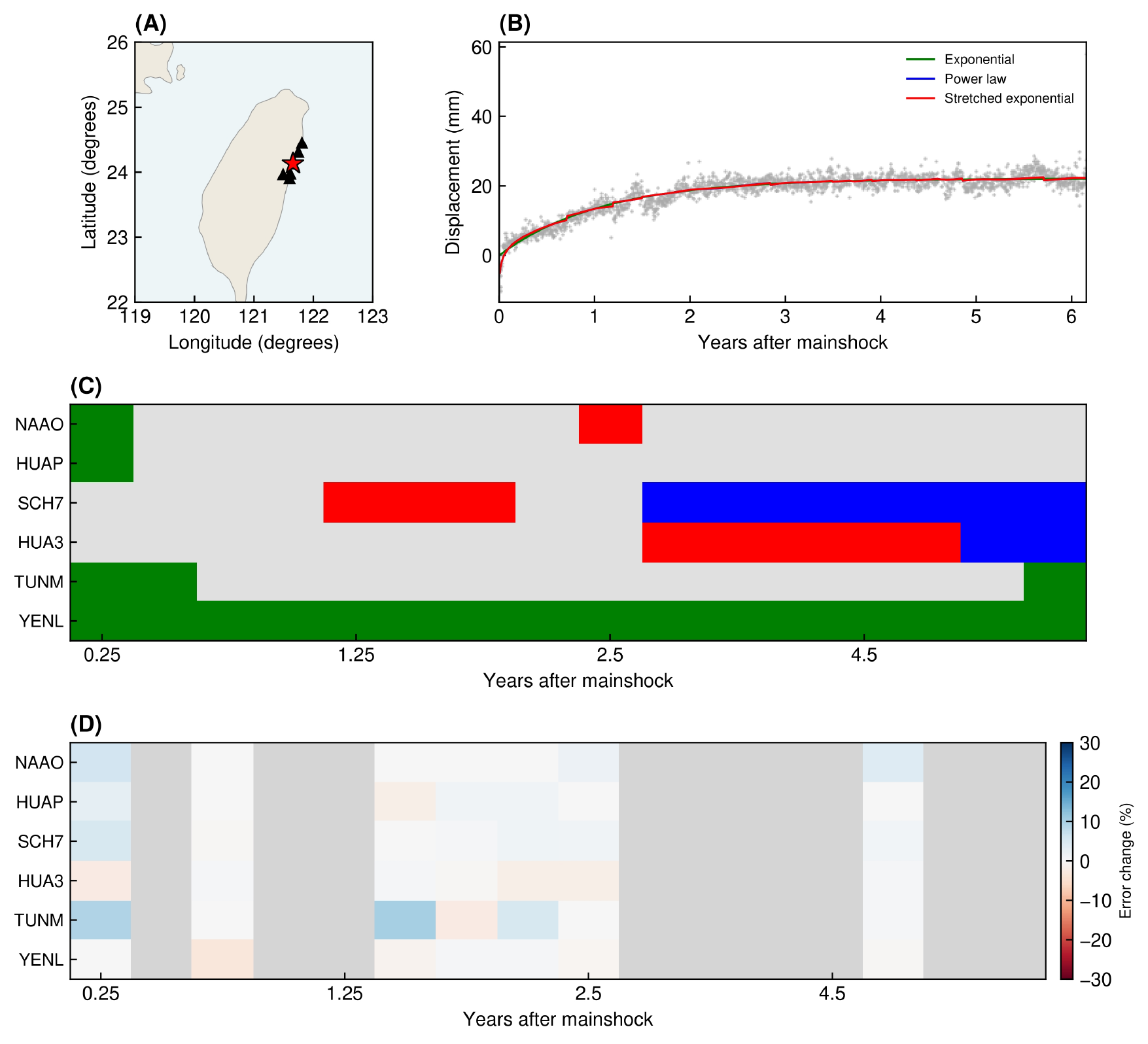}\caption{Post-seismic relaxation modeling after the Hualien 2018 earthquake, Taiwan. (A) Black triangles represent the employed GNSS stations; the red star marks the epicenter. (B) East displacement at station SCH7 with the three fits; seasonal, secular, coseismic slip and step terms are removed. (C) Preferred model at each station, requiring a BIC lead greater than 3; gray is unresolved and white unavailable. Green denotes the exponential, blue the power law and red the stretched exponential. (D) Stretched-exponential prediction error relative to the power law: red favors the stretched exponential, blue favors the power law, and grey indicates that the comparison is unavailable. Stations are listed in order from north to south.}\end{figure}

\clearpage\begin{figure}[p]\centering\includegraphics[width=\textwidth,height=.74\textheight,keepaspectratio]{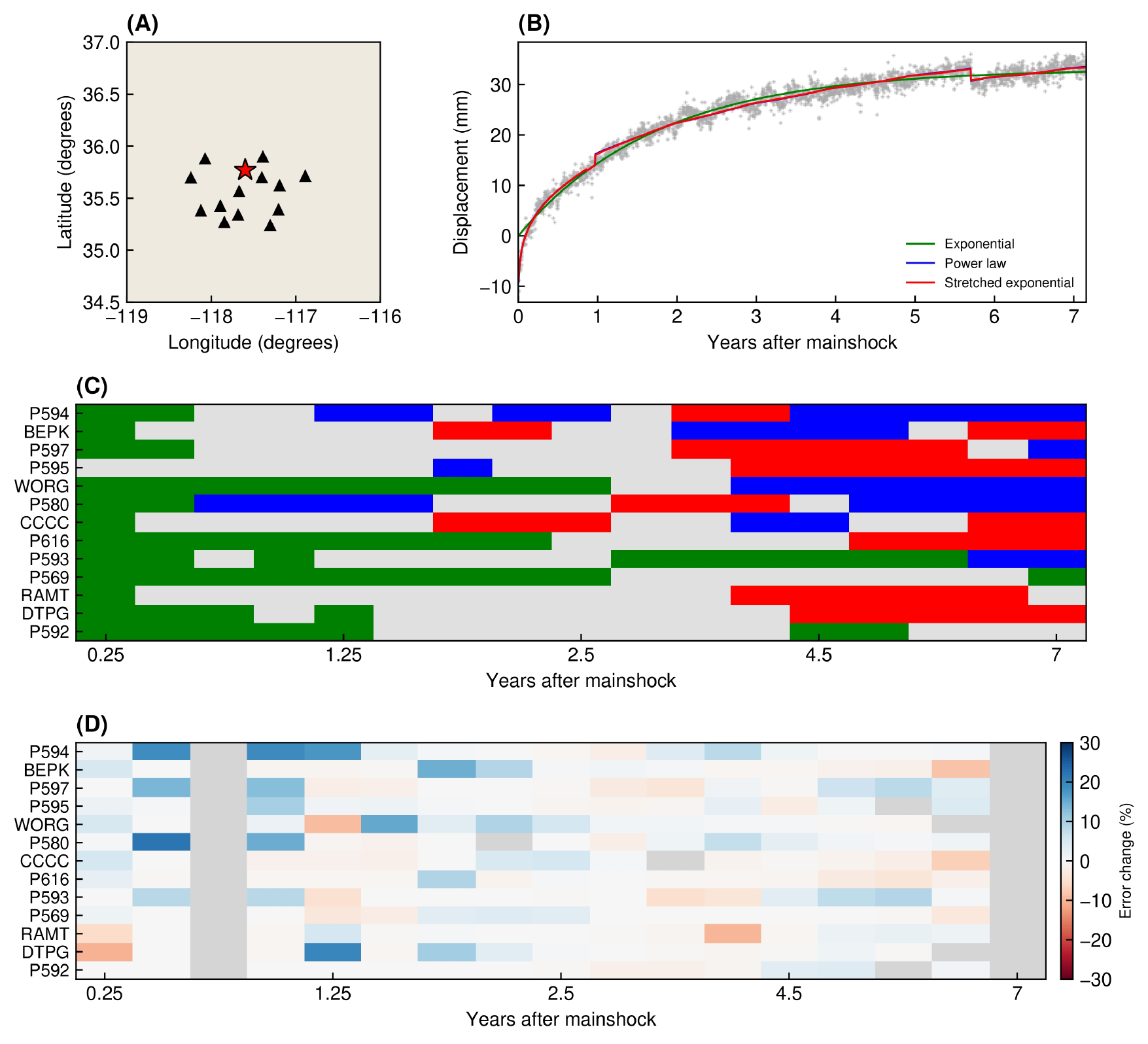}\caption{Post-seismic relaxation modeling after the Ridgecrest 2019 earthquake, California, USA. (A) Black triangles represent the employed GNSS stations; the red star marks the epicenter. (B) East displacement at station P595 with the three fits; seasonal, secular, coseismic slip and step terms are removed. (C) Preferred model at each station, requiring a BIC lead greater than 3; gray is unresolved and white unavailable. Green denotes the exponential, blue the power law and red the stretched exponential. (D) Stretched-exponential prediction error relative to the power law: red favors the stretched exponential, blue favors the power law, and grey indicates that the comparison is unavailable. Stations are listed in order from north to south.}\end{figure}

\clearpage\begin{figure}[p]\centering\includegraphics[width=\textwidth,height=.74\textheight,keepaspectratio]{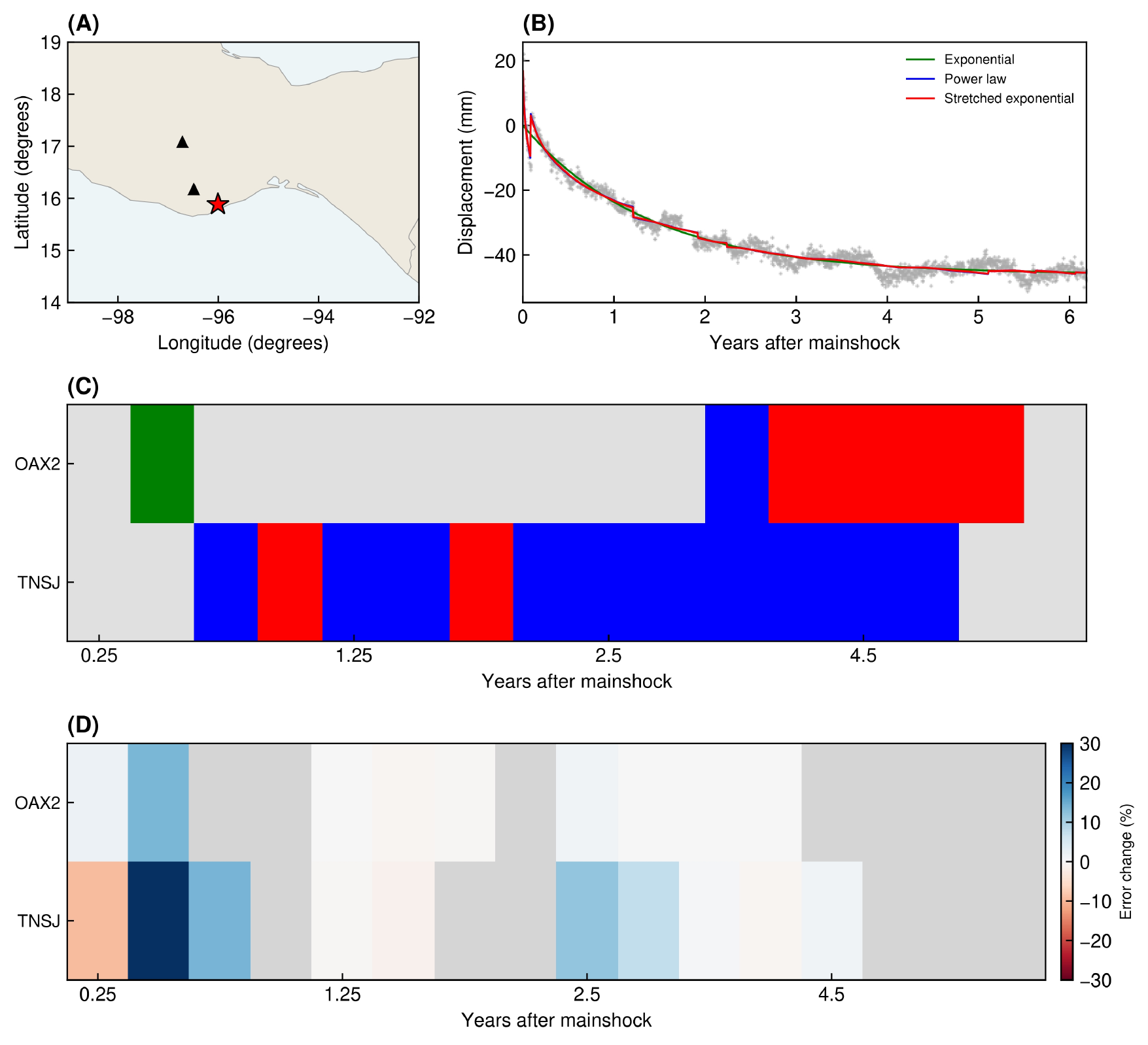}\caption{Post-seismic relaxation modeling after the Oaxaca 2020 earthquake, Mexico. (A) Black triangles represent the employed GNSS stations; the red star marks the epicenter. (B) East displacement at station TNSJ with the three fits; seasonal, secular, coseismic slip and step terms are removed. (C) Preferred model at each station, requiring a BIC lead greater than 3; gray is unresolved and white unavailable. Green denotes the exponential, blue the power law and red the stretched exponential. (D) Stretched-exponential prediction error relative to the power law: red favors the stretched exponential, blue favors the power law, and grey indicates that the comparison is unavailable. Stations are listed in order from north to south.}\end{figure}

\clearpage\begin{figure}[p]\centering\includegraphics[width=\textwidth,height=.74\textheight,keepaspectratio]{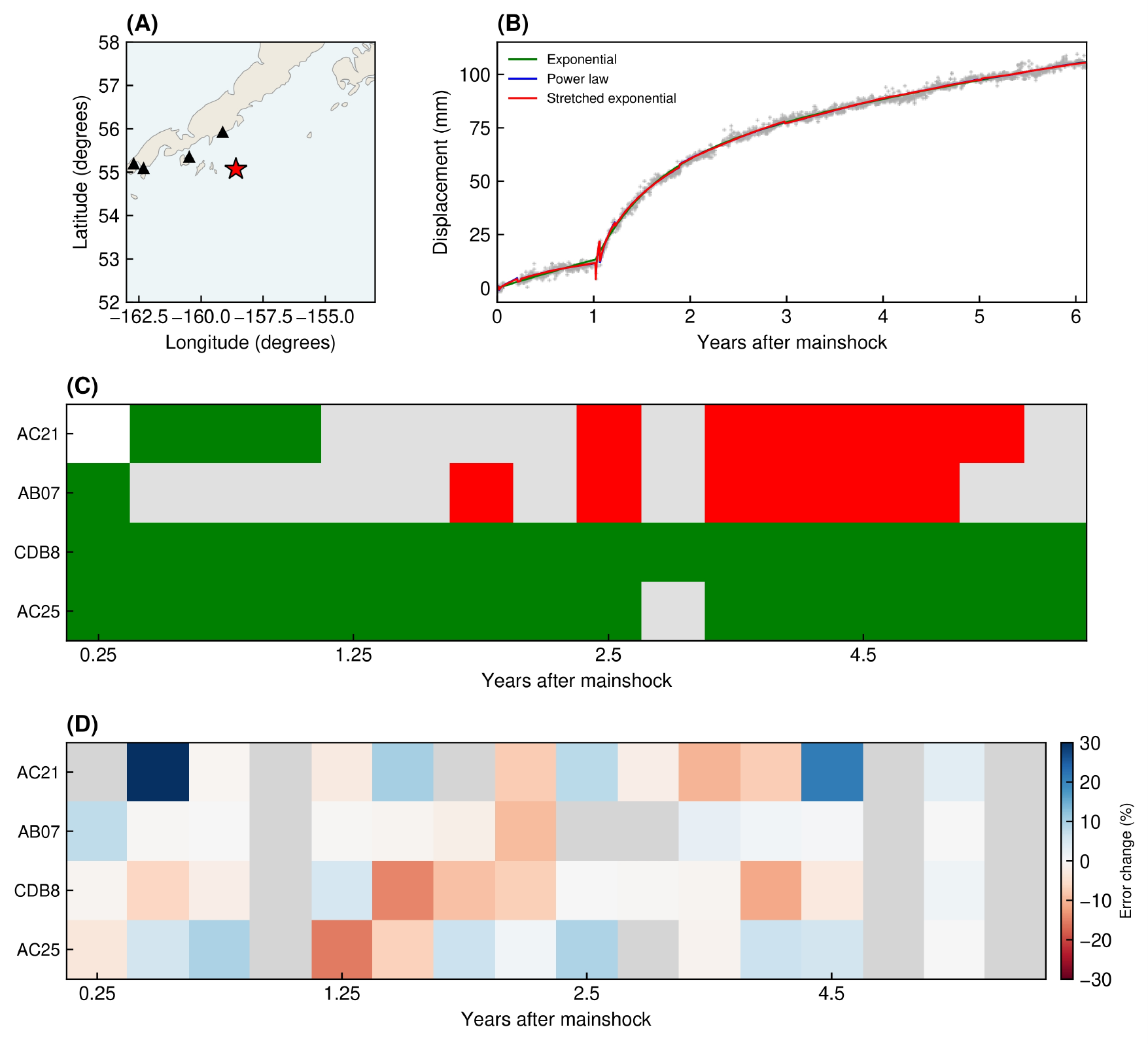}\caption{Post-seismic relaxation modeling after the Simeonof 2020 earthquake, Alaska, USA. (A) Black triangles represent the employed GNSS stations; the red star marks the epicenter. (B) East displacement at station AC21 with the three fits; seasonal, secular, coseismic slip and step terms are removed. (C) Preferred model at each station, requiring a BIC lead greater than 3; gray is unresolved and white unavailable. Green denotes the exponential, blue the power law and red the stretched exponential. (D) Stretched-exponential prediction error relative to the power law: red favors the stretched exponential, blue favors the power law, and grey indicates that the comparison is unavailable. Stations are listed in order from north to south.}\end{figure}

\begin{figure}[p]\centering\includegraphics[width=\textwidth,height=.53\textheight,keepaspectratio]{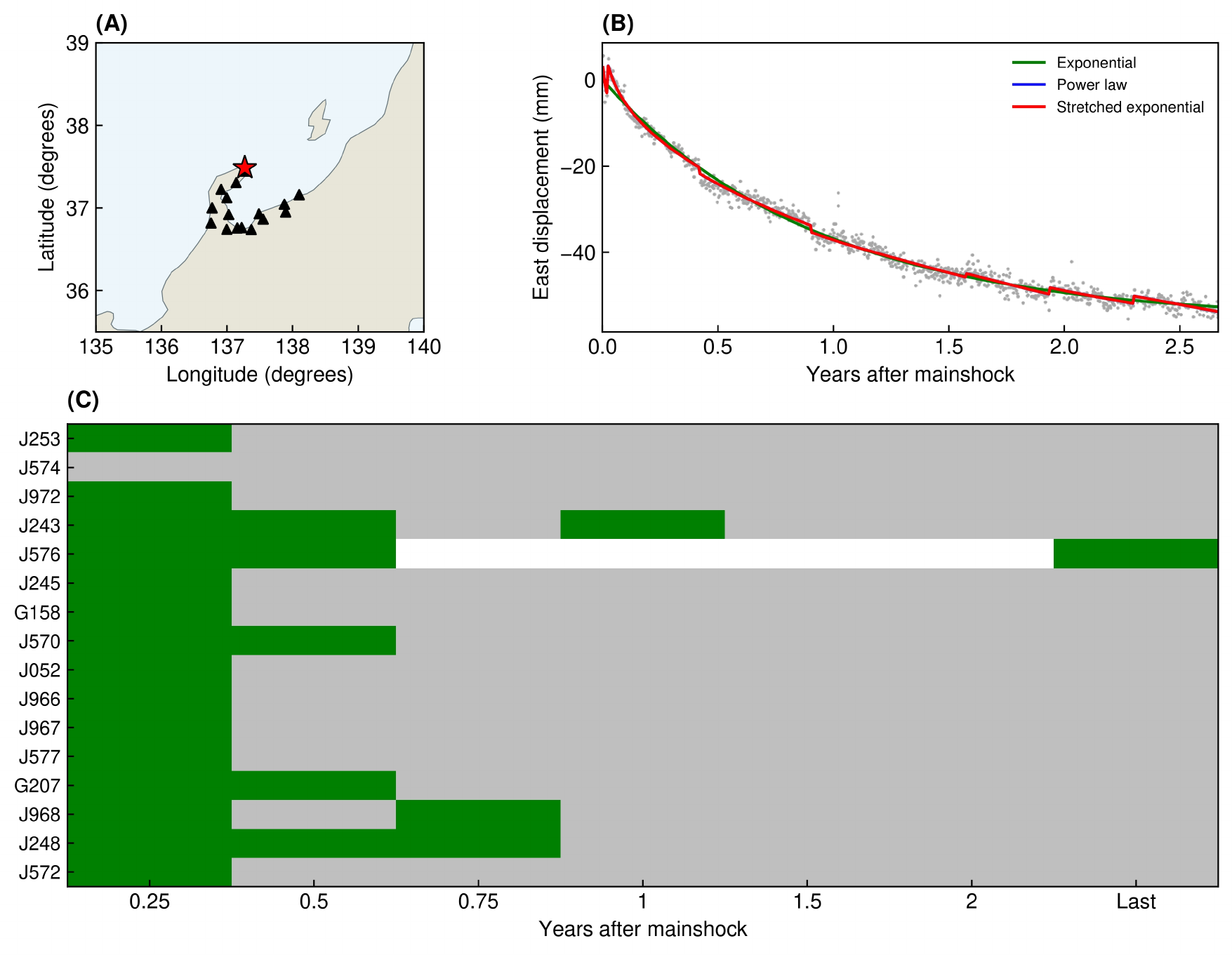}\caption{Post-seismic relaxation modeling after the Noto 2024 earthquake, Japan. (A) Black triangles represent the employed GNSS stations; the red star marks the epicenter. (B) East displacement at station J574 with the three fits; seasonal, secular, coseismic slip and step terms are removed. (C) Preferred model at each station, requiring a BIC lead greater than 3; gray is unresolved and white unavailable. Green denotes the exponential, blue the power law and red the stretched exponential. Stations are listed in order from north to south.}
\end{figure}

\begin{figure}[!p]
	\centering
	\includegraphics[width=\textwidth]{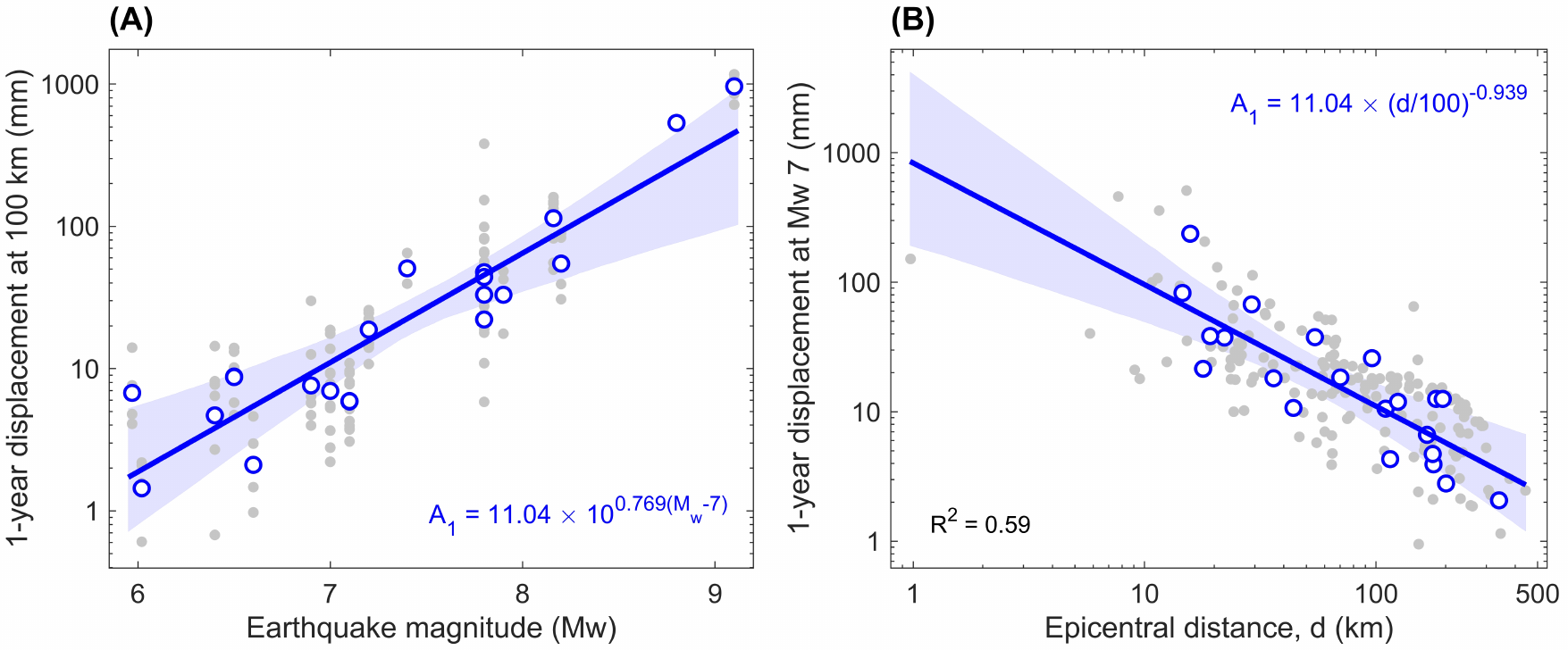}
	\caption{Amplitude of the postseismic displacement 1 year after the mainshock as a function of its magnitude and station distance. Grey points represent the 160 station amplitudes; red circles show the geometric averages for each of the 21 earthquakes. (A) Amplitudes adjusted to 100~km using the fitted distance coefficient, plotted against magnitude. (B) Amplitudes adjusted to $M_w=7$ using the fitted magnitude coefficient, plotted against epicentral distance. The blue line is the best-fitting power-law relation and shading represents its 95\% confidence intervals.}
	\label{fig:discussion_pl_scaling}
\end{figure}

\end{document}